\documentclass[a4paper,11pt]{article}
\pdfoutput=1
\usepackage{jheppub}
\usepackage[T1]{fontenc}
\usepackage{amsmath,amssymb,amsfonts}%
\usepackage{booktabs,graphicx,array,xspace,wasysym,placeins,hyperref}
\usepackage{multirow}%
\usepackage{mathrsfs}%
\usepackage[title]{appendix}%
\usepackage{xcolor}%
\usepackage{siunitx}
\usepackage{tikz}
\usepackage{listings}
\usetikzlibrary{arrows.meta,angles,quotes}
\usepackage{subcaption}
\usepackage[all]{hypcap}

\newcommand{\MCatNLO}{M\protect\scalebox{0.8}{C}@N\protect\scalebox{0.8}{LO}\xspace}

\newcommand{\CSS}{CSS\scalebox{0.8}{HOWER}\xspace}
\newcommand{\Comix}{C\protect\scalebox{0.8}{OMIX}\xspace}
\newcommand{\Ahadic}{A\protect\scalebox{0.8}{HADIC}\xspace}

\newcommand{\Amegic}{A\protect\scalebox{0.8}{MEGIC}\xspace}
\newcommand{\OpenLoops}{O\protect\scalebox{0.8}{PEN}L\protect\scalebox{0.8}{OOPS}\xspace}
\newcommand{\Collier}{C\protect\scalebox{0.8}{OLLIER}\xspace}
\newcommand{\CutTools}{C\protect\scalebox{0.8}{UT}T\protect\scalebox{0.8}{OOLS}\xspace}
\newcommand{\OneLOop}{O\protect\scalebox{0.8}{NE}LO\protect\scalebox{0.8}{OP}\xspace}
\newcommand{\LHAPDF}{L\protect\scalebox{0.8}{HAPDF}\xspace}
\newcommand{\HepMC}{H\protect\scalebox{0.8}{EP}MC\xspace}
\newcommand{\Sherpa}{S\scalebox{0.8}{HERPA}\xspace}
\newcommand{\Pythia}{P\scalebox{0.8}{YTHIA}\xspace}
\newcommand{\Rapgap}{R\scalebox{0.8}{APGAP}\xspace}
\newcommand\LHC{LHC\xspace}
\newcommand\ATLAS{ATLAS\xspace}
\newcommand\CMS{CMS\xspace}

\newcommand\LEP{LEP\xspace}
\newcommand\RHIC{RHIC\xspace}
\newcommand{\Rivet}{R\scalebox{0.8}{IVET}\xspace}

\newcommand\HERA{HERA\xspace}

\newcommand{\MSbar}{\ensuremath{\overline{\mathrm{MS}}}}
\newcommand{\nNNPDF}{\texttt{nNNPDF3.0}\xspace}
\newcommand{\nCTEQ}{\texttt{nCTEQ15WZSIH}\xspace}
\newcommand{\VALO}{\texttt{VALO1.0}\xspace}
\newcommand{\PLgamma}{\texttt{PL}\ensuremath{\gamma}\texttt{26}\xspace}

\hypersetup{hidelinks,
  pdfauthor={Enrico Bothmann, Peter Meinzinger},
  pdftitle={Photonuclear processes at the LHC at NLO+PS accuracy},
  pdfkeywords={QCD, Perturbation Theory}
}

\preprint{ZU-TH 58/26}
\title{Photonuclear processes at the LHC at NLO+PS accuracy}
\author[a]{Enrico Bothmann,}
\author[b,*]{Peter Meinzinger\note[*]{Corresponding author.}}

\affiliation[a]{IT Department, CERN, CH-1211 Geneva, Switzerland}
\affiliation[b]{Physik-Institut, Universit\"at Z\"urich,
  Winterthurerstrasse 190, CH-8057 Z\"urich, Switzerland}

\emailAdd{enrico.bothmann@cern.ch}
\emailAdd{peter.meinzinger@uzh.ch}

\abstract{
  Photonuclear jet and heavy-flavour production in ultra-peripheral heavy-ion collisions at the \LHC probes the partonic structure of both the nucleus and the photon. We present the first predictions for these processes at next-to-leading order (NLO) in QCD matched to parton showers, including direct and resolved photons, the full impact-parameter dependence of the photon flux, struck-parton position and hadronic survival probability.
  We compare with \ATLAS and \CMS measurements of photonuclear dijets and D$^0$ mesons, and give predictions for future measurements. Throughout, NLO corrections improve the agreement with data and parton-shower effects are important in the fiducial regions. The \ATLAS jet data are described well in the target-going direction at low transverse momenta, but underestimated by up to \SI{50}{\percent} in the photon-going direction, for which we discuss different causes. Our implementation will be publicly available in \Sherpa~3.1.
}


\begin{document}

\maketitle

\section{Introduction}

Due to their high charge, nuclei have a strong electromagnetic field which at relativistic energies translates to a high density of quasi-real photons~\cite{Bertulani:1987tz,Krauss:1997vr,Baur:2001jj,Bertulani:2005ru,Baltz:2007kq,Klein:2020fmr,Contreras:2026aqv}. At collider experiments like \RHIC or the \LHC, this leads to significant event rates of photon-induced processes in configurations known as Ultra-Peripheral Collisions (UPCs).
The flux of photons in this regime can be computed with the Equivalent Photon Approximation (EPA)~\cite{Fermi:1924tc,vonWeizsacker:1934nji,Williams:1934ad,Budnev:1975poe} and has been studied at various other colliders, for example in photoproduction at \HERA~\cite{Klasen:2002xb} or in the photon--photon scattering channels at \LEP~\cite{Nisius:1999cv}.

Photonic interactions at hadron or ion collider experiments can occur in either photon--photon or photon--nucleus collisions.
In the former, mainly electroweak final states have been of interest, for example lepton pairs~\cite{ATLAS:2017sfe,ATLAS:2020epq,ATLAS:2022srr,CMS:2020skx}, $\tau$-lepton pairs~\cite{ATLAS:2022ryk,CMS:2022arf,CMS:2024qjo,ATLAS:2026wrz}, $W$-boson pairs~\cite{CMS:2016rtz,ATLAS:2016lse,ATLAS:2020iwi,CMS:2022dmc}, or light-by-light scattering~\cite{ATLAS:2017fur,CMS:2018erd,ATLAS:2019azn,ATLAS:2020hii}.
In photon--nucleus interactions there have been studies of exclusive vector-meson photoproduction~\cite{ALICE:2012yye,ALICE:2019tqa,ALICE:2020ugp,ALICE:2021gpt,LHCb:2022ahs,CMS:2023snh,ATLAS:2025aav} and of inclusive hadron production and two-particle correlations~\cite{ATLAS:2021jhn,ATLAS:2025tof}, the latter also in photon--proton collisions~\cite{CMS:2022doq}.
Recently, \ATLAS and \CMS measured photon-initiated jet production in photon--lead collisions~\cite{CMS:2022lbi,ATLAS:2024mvt}, including events without nuclear breakup~\cite{ATLAS:2026cxr}, and \ATLAS observed that the nuclear modifications of the parton densities depend on the impact parameter~\cite{ATLAS:2026sct}. Furthermore, in the same channel, \CMS measured the production of D$^0$ mesons~\cite{CMS:2025jjx}, offering an excellent probe of the gluon densities in the nucleus.

From the theoretical side, photonuclear jet and heavy-flavour production has been studied at leading order (LO)~\cite{Strikman:2005yv,Klein:2002wm,Adeluyi:2012ds}, also at particle level with the LO matched to the parton shower (LO+PS) in \Pythia~8~\cite{Helenius:2018bai}, and $\mathrm{D}^0$ photoproduction has been computed in the colour-glass-condensate~\cite{Gimeno-Estivill:2025rbw} and colour-dipole~\cite{Goncalves:2025wwt} frameworks.
For specific final states, fixed-order calculations at next-to-leading order (NLO) in QCD are available, namely for photonuclear dijets~\cite{Guzey:2018dlm,Guzey:2019kik,Guzey:2020ehb}, recently including the full impact-parameter dependence~\cite{Eskola:2024fhf}, and for open charm in the FONLL framework~\cite{Cacciari:2025tgr}, which matches the NLO calculation to the resummation of logarithms of $p_\mathrm{T}/m_c$ at next-to-leading logarithmic accuracy.
In the photon--photon channel, NLO QCD for massive final states and electroweak corrections have been automated~\cite{Shao:2025bma}, and the azimuthal decorrelation of dijets has been computed with resummation at next-to-leading logarithmic accuracy~\cite{Zhang:2022tee}.

In this manuscript, we compute photonuclear jet and heavy-flavour production at NLO in QCD matched to the parton shower (NLO+PS) with \Sherpa, building on its implementation of resolved photons~\cite{Hoeche:2023gme}, of NLO+PS photoproduction~\cite{Meinzinger:2023xuf}, and of the impact-parameter-dependent photon flux in UPCs~\cite{Krauss:2026dnq}. This is the first computation of these final states in UPCs at NLO+PS, and it includes the full impact-parameter dependence, as the photon flux is computed from a numerical Fourier transform of the nuclear form factor, and the position of the struck parton inside the nucleus is sampled from the Woods--Saxon thickness function. Although we focus on photonuclear collisions, our implementation is fully general and extends to jet production in photon--photon collisions as well.

We organise the paper as follows. In section~\ref{sec:flux} we describe the photon flux and the collision geometry, including the hadronic survival probability and the correction for electromagnetic breakup of the photon emitter. In section~\ref{sec:setup} we detail the setup of the calculation and the extensions of \Sherpa it required. In section~\ref{sec:results} we compare our predictions with the \ATLAS measurement of photonuclear jet production, with the \CMS measurement of azimuthal correlations in dijets, for which we also give predictions in a prospective selection for follow-up studies, and with the \CMS measurement of $\mathrm{D}^0$ photoproduction. We conclude in section~\ref{sec:conclusions}.

\section{Photon flux and collision geometry}
\label{sec:flux}

\begin{figure}[tbp]
  \centering
  \begin{tikzpicture}[>=Stealth, scale=1.25]
    \coordinate (A1) at (-2.5,0);
    \coordinate (A2) at (2.5,0);
    \coordinate (collision) at (2.15,0.75);

    \fill[gray!30] (A1) circle (1.1cm);
    \draw[thick] (A1) circle (1.1cm);
    \fill[gray!30] (A2) circle (1.1cm);
    \draw[thick] (A2) circle (1.1cm);
    \fill (A1) circle (1.2pt);
    \fill (A2) circle (1.2pt);
    \node[below=4pt] at (A1) {emitter};
    \node[below=4pt] at (A2) {target};

    \draw[dashed] (A1) -- (A2) node[midway,below] {$b$};

    \draw[->] (A1) -- (collision) node[midway,above] {$\vec{b}_\gamma$};
    \draw[->] (A2) -- (collision) node[midway,right] {$\vec{s}$};

    \fill (collision) circle (2pt);
    \node[pin={[pin distance=0.55cm,pin edge={thin}]70:{$\gamma A \to X$}}] at (collision) {};

    \draw pic [draw, angle radius=0.45cm, angle eccentricity=1.55, "$\varphi$"] {angle = A1--collision--A2};
  \end{tikzpicture}
  \caption{Collision geometry in the transverse plane. The photon is emitted at $\vec{b}_\gamma$ from the centre of the emitter and meets the struck parton of the target at $\vec{s}$ from the centre of the target, at an angle $\varphi$ between the two. The nuclei pass each other at the impact parameter $b=|\vec{b}_\gamma-\vec{s}|$.}
  \label{fig:geometric-setup}
\end{figure}
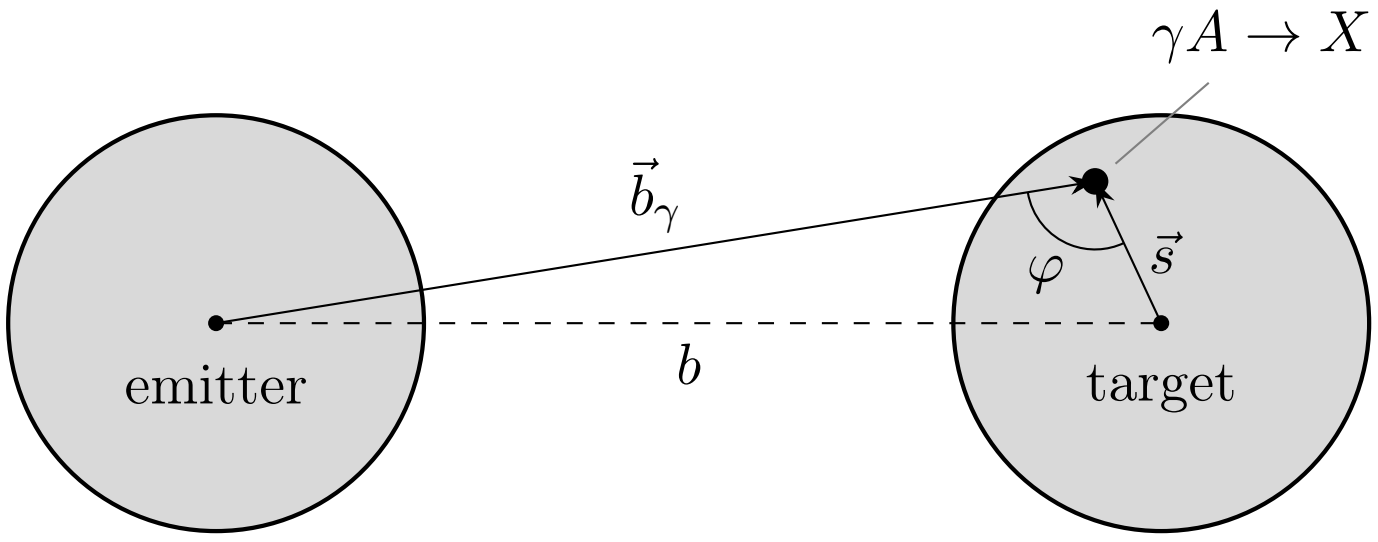

Predictions for photonuclear collisions at the \LHC must take into account the transverse separation of emitter and target nucleus, i.e.\ the impact parameter, to model the tagging requirements typically put on such measurements and to exclude non-peripheral collisions.
We therefore apply the factorisation formula
\begin{equation}
  \begin{split}
    \sigma = \sum_{i,j} &\int\mathrm{d}x_\gamma \int\mathrm{d}^2\vec{b}_\gamma\; N_\gamma(x_\gamma,b_\gamma)
    \int\mathrm{d}^2\vec{s}\; T_\mathrm{A}(s)
    \int\mathrm{d}x_i\; f_{i/\gamma}(x_i,\mu_\mathrm{F}^2) \\
    &{} \times \int\mathrm{d}x_j\; f_{j/N}(x_j,\mu_\mathrm{F}^2)\;
    P_\mathrm{surv}(b)\;
    \hat{\sigma}_{ij}(x_\gamma x_i,x_j;\mu_\mathrm{F},\mu_\mathrm{R})\,,
  \end{split}
  \label{eq:factorisation}
\end{equation}
where $x_\gamma$ is the photon energy as a fraction of the beam energy per nucleon, $N_\gamma$ the photon flux at the transverse position $\vec{b}_\gamma$ of the photon relative to the centre of the emitting nucleus, and $f_{i/\gamma}$ the parton distribution of the photon, with $f_{\gamma/\gamma}(x)=\delta(1-x)$ for the direct component. On the target side, the struck parton sits at the transverse position $\vec{s}$ relative to the centre of the target, distributed according to the nuclear thickness function $T_\mathrm{A}$ of eq.~\eqref{eq:thickness}, which is normalised to the mass number $A$, and $f_{j/N}$ is the parton distribution per nucleon, which we take to be independent of $\vec{s}$. The partons carry the momentum fractions $x_i$ of the photon and $x_j$ of the nucleon, and $\mu_\mathrm{F}$ and $\mu_\mathrm{R}$ are the factorisation and renormalisation scales. The formula gives the cross section for a photon emitted by one of the two nuclei, with the collision geometry sketched in figure~\ref{fig:geometric-setup}.

\begin{figure}[tbp]
  \centering
  \includegraphics[width=0.7\textwidth]{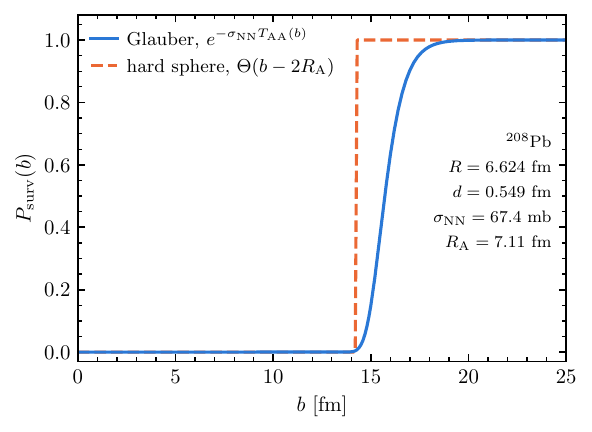}
  \caption{Survival probability $P_\mathrm{surv}$ of eq.~\eqref{eq:survival} for Pb+Pb collisions at $\sqrt{s_\mathrm{NN}}=\SI{5.02}{\TeV}$ against the impact parameter $b$, compared with a hard-sphere cutoff at $b=2R_\mathrm{A}$, with $R_\mathrm{A}=1.2\,A^{1/3}\,\si{\femto\metre}$.}
  \label{fig:survival}
\end{figure}

$P_\mathrm{surv}(b)$ denotes the probability that the two nuclei pass each other at impact parameter $b=|\vec{b}|$, with $\vec{b}=\vec{b}_\gamma-\vec{s}$, without a hadronic interaction, which would otherwise break up the nuclei and spoil the ultra-peripheral signature.
In the optical Glauber model~\cite{Loizides:2017ack},
the survival probability is given by
\begin{equation}
  P_\mathrm{surv}(b) = \exp\left[-\sigma_\mathrm{NN}\,T_\mathrm{AA}(b)\right]\,,
  \qquad
  T_\mathrm{AA}(b) = \int\mathrm{d}^2\vec{r}_\perp\;T_\mathrm{A}(|\vec{r}_\perp|)\,T_\mathrm{A}(|\vec{b}-\vec{r}_\perp|)\,,
  \label{eq:survival}
\end{equation}
with the \emph{inelastic} nucleon--nucleon cross section $\sigma_\mathrm{NN}$ and the nuclear thickness function
\begin{equation}
  T_\mathrm{A}(r_\perp) = \int\mathrm{d}z\;\rho\left(\sqrt{r_\perp^2+z^2}\right)\,,
  \qquad
  \rho(r) = \frac{\rho_0}{1+\exp\left[(r-R)/d\right]}\,,
  \label{eq:thickness}
\end{equation}
where $\rho$ is a Woods--Saxon density, with $\rho_0$ fixed by the normalisation to the mass number $A$. For ${}^{208}$Pb we use $R=\SI{6.624}{\femto\metre}$ and $d=\SI{0.549}{\femto\metre}$, measured for the charge density in elastic electron scattering~\cite{DeJager:1974liz}, and take the same density for the nucleons, neglecting the neutron skin. With $\sigma_\mathrm{NN}=\SI{67.4}{\milli\barn}$ at a nucleon--nucleon centre-of-mass energy of $\sqrt{s_\mathrm{NN}}=\SI{5.02}{\TeV}$ from the $\ln^2 s_\mathrm{NN}$ fit of ref.~\cite{Loizides:2017ack}, $P_\mathrm{surv}$ rises from \SI{10}{\percent} at $b=\SI{14.9}{\femto\metre}$ to \SI{90}{\percent} at $b=\SI{17.0}{\femto\metre}$, as shown in figure~\ref{fig:survival}. It reaches \SI{50}{\percent} at $b=\SI{15.7}{\femto\metre}$, about \SI{1.5}{\femto\metre} beyond the hard-sphere cutoff at $2R_\mathrm{A}=\SI{14.2}{\femto\metre}$, with the naive nuclear radius $R_\mathrm{A}=A^{1/3}\cdot1.2\,\si{\femto\metre}=\SI{7.11}{\femto\metre}$ as used in ref.~\cite{Krauss:2026dnq}. At $b=2R_\mathrm{A}$ the nuclei still overlap enough for $\sigma_\mathrm{NN}T_\mathrm{AA}\approx5$ nucleon--nucleon interactions on average, and only \SI{0.5}{\percent} of the collisions survive.

The photon flux at transverse distance $b_\gamma = |\vec{b}_\gamma|$ from an emitter of charge $Z$ follows from the Fourier transform of its electromagnetic form factor~\cite{Vidovic:1992ik},
\begin{equation}
  N_\gamma(x_\gamma,b_\gamma) = \frac{Z^2\alpha}{\pi^2}\,\frac{1}{x_\gamma(1-x_\gamma)}
  \left|\int_0^\infty\mathrm{d}q_\perp\,\frac{q_\perp^2}{Q^2}\,F(Q^2)\,J_1(b_\gamma q_\perp)\right|^2,
  \qquad
  Q^2 = \frac{q_\perp^2+x_\gamma^2 m_N^2}{1-x_\gamma}\,,
  \label{eq:flux}
\end{equation}
where $\alpha$ is the electromagnetic coupling, $m_N$ the nucleon mass,
and $J_1$ the Bessel function of the first kind.
The form factor is the Fourier transform of the nuclear density $\rho$ given in eq.~\eqref{eq:thickness},
\begin{equation}
  F(Q^2) = \frac{4\pi}{A}\int_0^\infty\mathrm{d}r\,r^2\rho(r)\,\frac{\sin(Qr)}{Qr}\,.
  \label{eq:formfactor}
\end{equation}
Integrated over $\vec{b}_\gamma$, eq.~\eqref{eq:flux} gives the electric term of the equivalent-photon flux~\cite{Budnev:1975poe}. At large $b_\gamma$, where $F\to1$, it approaches the point-like result
\begin{equation}
  N_\gamma(x_\gamma,b_\gamma) \to \frac{Z^2\alpha}{\pi^2}\,x_\gamma(1-x_\gamma)\,m_N^2\,K_1^2(x_\gamma m_N b_\gamma)\,,
  \label{eq:fluxpointlike}
\end{equation}
with $K_1$ the modified Bessel function of the second kind. We use this limit as an approximation at large distances $b_\gamma > 10\, R$.

Most measurements use a requirement of zero neutrons in the Zero Degree Calorimeter (ZDC) to tag the photon-emitting side. Our predictions in the EPA are inclusive on the emitter and hence include electromagnetic breakup. To correct for this, we use the no-breakup fraction that \ATLAS~\cite{ATLAS:2024mvt} measured as a function of $z_\gamma = (m_\mathrm{jets}/\sqrt{s_\mathrm{NN}})\,e^{y_\mathrm{jets}}$,\footnote{%
The kinematic quantities
$m_\mathrm{jets}$ and $y_\mathrm{jets}$
entering the definition of $z_\gamma$ are defined in section~\ref{sec:atlas}.%
} and fitted quadratically in $\ln z_\gamma$~\cite{hepdata.156979.v1}:
\begin{equation}
  f_\mathrm{noBU}(z_\gamma) = -0.4192 - 0.2504\,\ln z_\gamma - 0.01233\,\ln^2 z_\gamma\,.
  \label{eq:nobreakup}
\end{equation}
The fit is constrained by data for $2\times10^{-4}<z_\gamma<0.027$ and extrapolated beyond that range. It crosses zero at $z_\gamma=0.159$, above which we set it to zero.
In the respective analyses, we apply this correction as an event-by-event weight, without propagating the relative fit uncertainty of \SIrange{3}{9}{\percent} to our predictions.

\section{Setup}\label{sec:setup}

We perform the calculation with a pre-release of \Sherpa~3.1.0~\cite{Sherpa:2024mfk}, including the implementation of the photon flux of ref.~\cite{Krauss:2026dnq}. Tree-level matrix elements are computed using the internal \Amegic~\cite{Krauss:2001iv} and \Comix~\cite{Gleisberg:2008fv} modules. The NLO calculation is matched to \Sherpa{}'s \CSS parton shower~\cite{Schumann:2007mg} with the \MCatNLO method~\cite{Frixione:2002ik} as automated in \Sherpa~\cite{Hoeche:2011fd}, with an automated computation of Catani--Seymour dipole subtraction terms~\cite{Gleisberg:2007md,Schonherr:2017qcj}. We do not model multiple parton interactions or QED radiation. Hadronisation of the final-state partons is modelled with the cluster fragmentation model \Ahadic~\cite{Chahal:2022rid}.
For the strong coupling we use $\alpha_\mathrm{s}(m_Z)=0.118$ with three-loop running.
For the electroweak parameters we use the $\alpha(0)$ scheme of \Sherpa, with $\alpha=1/137.036$, $m_W=\SI{80.379}{\GeV}$, $m_Z=\SI{91.1876}{\GeV}$, $\Gamma_W=\SI{2.085}{\GeV}$ and $\Gamma_Z=\SI{2.4952}{\GeV}$.
One-loop matrix elements are provided by \OpenLoops~2~\cite{Cascioli:2011va,Buccioni:2017yxi,Buccioni:2019sur}, which internally uses \Collier~\cite{Denner:2016kdg}, \CutTools~\cite{Ossola:2007ax} and \OneLOop~\cite{vanHameren:2010cp}. 
Parton distributions are accessed through \LHAPDF{}6~\cite{Buckley:2014ana}, and the scale and PDF variations are evaluated with the on-the-fly reweighting of \Sherpa~\cite{Bothmann:2016nao}. All analyses are performed in the \Rivet~\cite{Bierlich:2019rhm} framework using the \HepMC{}3 format~\cite{Buckley:2019xhk}.

Building on the $b_\gamma$-dependent photon flux of ref.~\cite{Krauss:2026dnq}, eq.~\eqref{eq:flux}, the calculation requires further extensions to \Sherpa, which will be part of the version~3.1 release.
The position $\vec{s}$ of the struck parton is sampled from the transverse profile $T_\mathrm{A}(s)/A$ of the target, eq.~\eqref{eq:thickness}, at an azimuth $\varphi$ relative to $\vec{b}_\gamma$ that is sampled uniformly.
This determines the impact parameter $b=\sqrt{b_\gamma^2+s^2-2b_\gamma s\cos\varphi}$, at which each event is weighted with the optical-Glauber survival probability of eq.~\eqref{eq:survival}.
The on-the-fly variations needed several changes for asymmetric beam setups, which were not supported in earlier \Sherpa versions, and in particular for setups with a photon and a nucleus in the initial state. Variations are now allowed for beams that carry a PDF on one side only, and they can be restricted to one beam, which separates the nuclear-PDF from the photon-PDF variations. The PDF ratios for reweighting initial-state shower splittings are evaluated for the correct beam, and $\alpha_\mathrm{s}$ is kept fixed under PDF variations when it is not taken from the PDF set. We validated the improved implementation of the on-the-fly variations for our setups against dedicated runs with varied scales and PDFs.

We simulate Pb+Pb collisions at $\sqrt{s_\mathrm{NN}}=\SI{5.02}{\TeV}$ and at \SI{5.36}{\TeV} for the $\mathrm{D}^0$ measurement. The photon flux, the survival probability, and the transverse position of the struck parton follow eqs.~\eqref{eq:survival}--\eqref{eq:flux}, all with the same Woods--Saxon density, and the nuclear PDF is \nNNPDF~\cite{AbdulKhalek:2022fyi} for ${}^{208}$Pb at NLO. For the \ATLAS jets we compare with the \nCTEQ fit~\cite{Duwentaster:2021ioo} for ${}^{208}$Pb at NLO, using only its central member.
The direct part consists of $\gamma j\to jj$ at $\mathcal{O}(\alpha\alpha_\mathrm{s})$ and the resolved part of $jj\to jj$ at $\mathcal{O}(\alpha_\mathrm{s}^2)$, where $j$ denotes any QCD parton. Both processes are computed at NLO QCD in the \MSbar\ scheme, matched to the parton shower. The resolved part uses the NLO photon PDFs \VALO~\cite{Chithirasreemadam:2026mqp}, our nominal choice for the jets, and \PLgamma~\cite{Buckley:2026tbf}. 

Renormalisation, factorisation and shower starting scales are set to $\mu_\mathrm{R}=\mu_\mathrm{F}=\mu_\mathrm{Q}=H_\mathrm{T}/2$, with $H_\mathrm{T}$ the scalar sum of the final-state parton transverse momenta. The scale uncertainties are given by the 7-point variation of $\mu_\mathrm{R}$ and $\mu_\mathrm{F}$ by factors of two, and the PDF uncertainties by the \nNNPDF replicas on the nucleus side and by the replicas of the photon PDF in use on the photon side.

For the $\mathrm{D}^0$ mesons we generate instead $\gamma j\to Q\bar{Q}$ and $jj\to Q\bar{Q}$ with massive charm and bottom quarks $Q$ at NLO matched to the parton shower, with $m_c = \SI{1.42}{\GeV}$ and $m_b = \SI{4.92}{\GeV}$, and hence include both prompt and non-prompt $\mathrm{D}^0$ production. For the photon PDF we use \PLgamma rather than \VALO, since its 4-flavour scheme is closer to our treatment of massive charm and bottom quarks. We note that there are neither 3-flavour photon nor nuclear PDFs, hence our calculation is not strictly consistent. We evaluate the scales at half the scalar sum of the transverse masses, $\mu_\mathrm{R}=\mu_\mathrm{F}=\mu_\mathrm{Q}=H_\mathrm{T,M}/2$, with $H_\mathrm{T,M}=\sum_i m_{\mathrm{T},i}$ and $m_{\mathrm{T},i}^2=m_i^2+p_{\mathrm{T},i}^2$.
The \Sherpa run cards of all setups are given in appendix~\ref{app:runcards}.

In figure~\ref{fig:pdf-compare} we compare the two photon PDF sets. \VALO is fitted to DIS data and \PLgamma to jet data, starting from the same \textit{ansatz}. 
On the one hand, the DIS data do not directly constrain the gluon density, while on the other hand the jet data cannot separate quarks and gluons. 
As a consequence the two fits yield different behaviour, especially in the small-$x$ region, and do not agree within their uncertainties.
As discussed in ref.~\cite{Buckley:2026tbf}, this suggests that a combined fit to DIS and jet data is necessary to reliably constrain all parton densities.

\begin{figure}[htbp]
  \centering
  \includegraphics{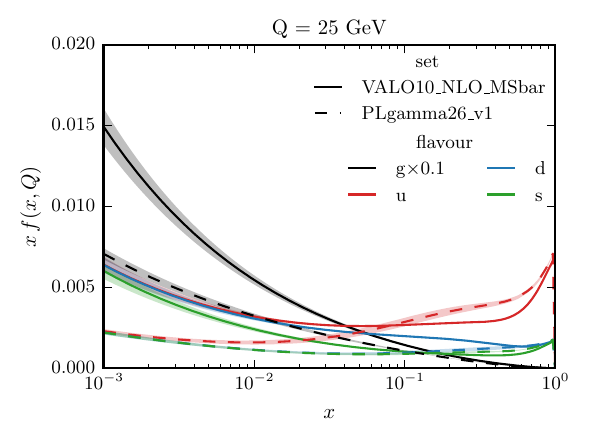}
  \caption{Comparison of the photon PDF sets \VALO and \PLgamma, for $g$, scaled down by a factor of 10, and $u$, $d$ and $s$, at a scale $Q = \SI{25}{\GeV}$. Bands show the standard deviation of the replicas of each set.}\label{fig:pdf-compare}
\end{figure}

\begin{figure}[htbp]
  \centering
  \includegraphics{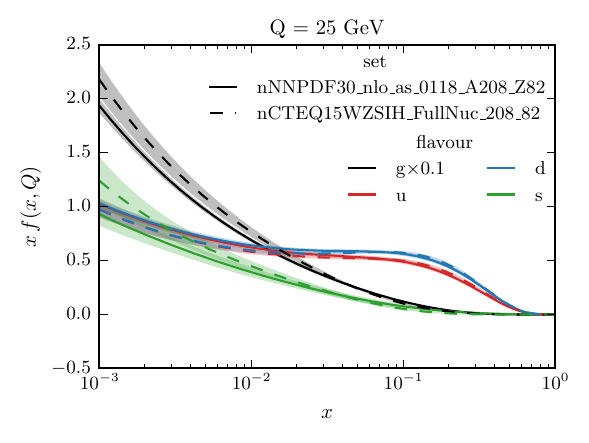}
  \caption{Comparison of the nuclear PDF sets \nNNPDF and \nCTEQ for ${}^{208}$Pb per nucleon, for $g$, scaled down by a factor of 10, and $u$, $d$ and $s$, at a scale $Q = \SI{25}{\GeV}$. Bands show the uncertainty of each set at the \SI{68}{\percent} confidence level, the standard deviation of the \nNNPDF replicas and the Hessian uncertainty of \nCTEQ rescaled from its \SI{90}{\percent} confidence level.}\label{fig:npdf-compare}
\end{figure}

Figure~\ref{fig:npdf-compare} compares the two nuclear PDFs in the same way, for momentum fractions down to $x=10^{-3}$, which covers the range of $x_\mathrm{A}$ probed by the \ATLAS measurement. The two sets agree well in the $u$ and $d$ densities, where \nCTEQ lies slightly below \nNNPDF at small $x$. The gluon, which enters the direct part through $\gamma g\to q\bar{q}$, is larger in \nCTEQ at small $x$ and smaller at large $x$, slightly beyond the uncertainty bands, and \nNNPDF has the smaller uncertainty throughout.

\section{Results}
\label{sec:results}

\subsection{Photonuclear jet production by \ATLAS}
\label{sec:atlas}

The \ATLAS collaboration measured photonuclear jet production in ultra-peripheral Pb+Pb collisions at $\sqrt{s_\mathrm{NN}}=\SI{5.02}{\TeV}$, using \SI{1.72}{\per\nano\barn} of data recorded in 2018~\cite{ATLAS:2024mvt}. Events must have no neutrons in the ZDC on the side of the photon emitter ($0n$) and at least one on the side of the target ($Xn$). Jets are reconstructed with the anti-$k_\mathrm{T}$ algorithm with $R=0.4$, and at least two jets with $p_\mathrm{T}>\SI{15}{\GeV}$ and $|\eta|<4.4$ are required. All such jets form the jet system, with the scalar sum of transverse momenta $H_\mathrm{T}$, the mass $m_\mathrm{jets}$ and the rapidity $y_\mathrm{jets}$, which is positive in the photon direction. The mass must satisfy $0.9\,H_\mathrm{T}<m_\mathrm{jets}<4\,H_\mathrm{T}$, and the measurement covers $\SI{35}{\GeV}<H_\mathrm{T}<\SI{275}{\GeV}$. 

The measured cross section is triple-differential in two sets of variables, $(H_\mathrm{T},y_\mathrm{jets},m_\mathrm{jets})$ and $(H_\mathrm{T},x_\mathrm{A},z_\gamma)$, with $z_\gamma$ as in section~\ref{sec:flux} and $x_\mathrm{A}=(m_\mathrm{jets}/\sqrt{s_\mathrm{NN}})\,e^{-y_\mathrm{jets}}$. At leading order, $z_\gamma$ and $x_\mathrm{A}$ equal $x_\gamma x_i$ and $x_j$ of eq.~\eqref{eq:factorisation}. We show the first set here and the second in appendix~\ref{app:atlas-xz}. Our predictions are weighted by the no-breakup probability of eq.~\eqref{eq:nobreakup}, which comes from this measurement. The $Xn$ requirement needs no correction if the struck nucleus emits neutrons in every event, which we assume.

\begin{figure}[p]
  \centering
  \includegraphics[width=\textwidth]{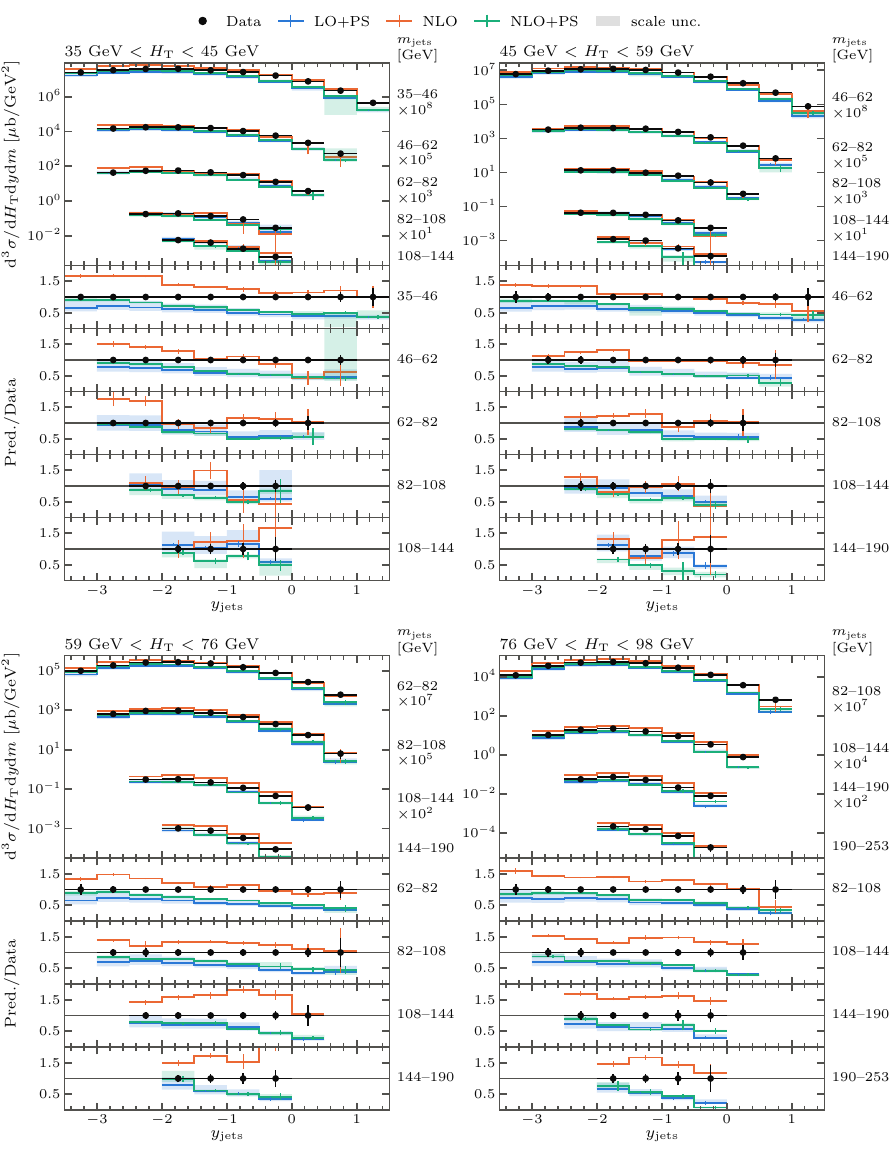}
  \caption{\Sherpa LO+PS, NLO+PS and fixed-order NLO predictions for the cross section differential in $H_\mathrm{T}$, $y_\mathrm{jets}$ and $m_\mathrm{jets}$ against $y_\mathrm{jets}$, compared with \ATLAS data, for $\SI{35}{\GeV}<H_\mathrm{T}<\SI{98}{\GeV}$. Panels show $m_\mathrm{jets}$ slices, offset by the factors given, with the ratio to the data per slice. Bands show the scale uncertainty of LO+PS and NLO+PS, the envelope of the 7-point variation of $\mu_\mathrm{R}$ and $\mu_\mathrm{F}$ by factors of two, and vertical bars the MC statistical uncertainty. The scale variations of fixed-order NLO are not shown.}
  \label{fig:atlas-ym-compare-1}
\end{figure}

\begin{figure}[p]
  \centering
  \includegraphics[width=\textwidth]{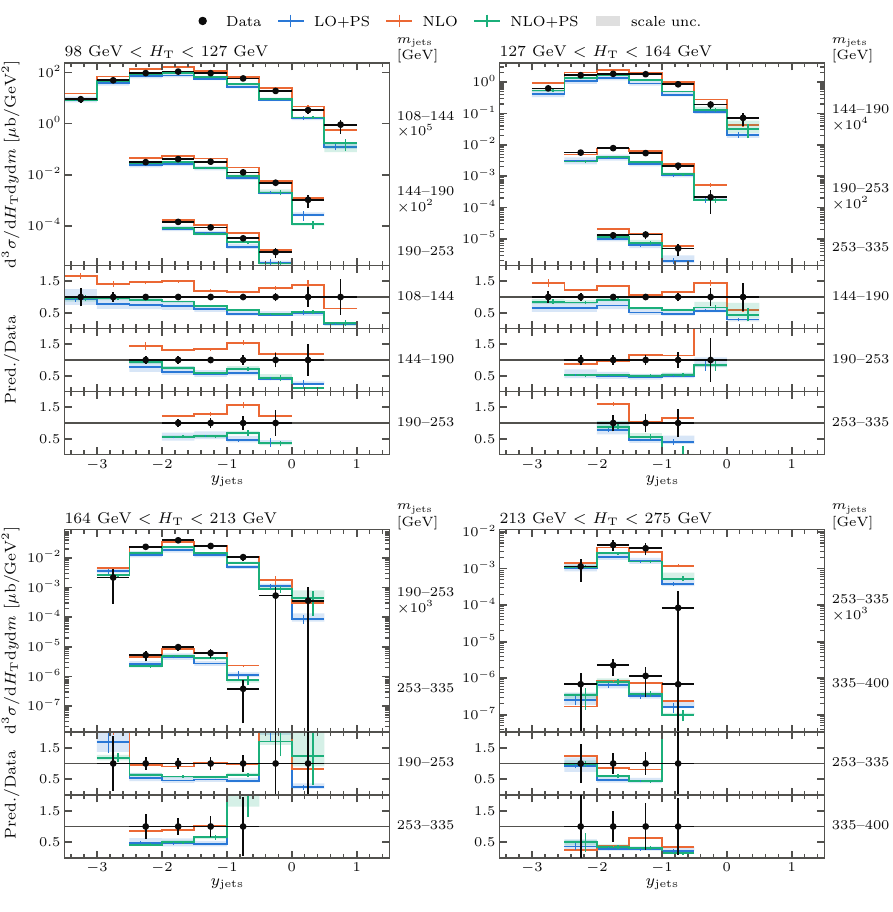}
  \caption{As figure~\ref{fig:atlas-ym-compare-1}, for $\SI{98}{\GeV}<H_\mathrm{T}<\SI{275}{\GeV}$.}
  \label{fig:atlas-ym-compare-2}
\end{figure}

In figures~\ref{fig:atlas-ym-compare-1} and \ref{fig:atlas-ym-compare-2}, we compare the NLO+PS against LO+PS and fixed-order NLO computations.
The parton-shower-matched computations are shown with their 7-point scale variations; for fixed-order NLO we show only the central prediction for reference, since its scale uncertainty grows rapidly close to the thresholds of the selection cuts.
Going from LO+PS to NLO+PS, the cross section typically increases by about \SI{30}{\percent}, which improves the description of the data and follows from the phase space opened beyond LO due to the combination of the jet threshold of \SI{15}{\GeV} with $H_\mathrm{T}>\SI{35}{\GeV}$. The increase in cross section is much more pronounced in the fixed-order NLO calculation, which is around \SI{50}{\percent} higher than the NLO+PS prediction. This indicates that in this measurement, effects of parton showering and hadronisation are non-negligible and lead to significant parts of the cross section failing the cuts.

\begin{figure}[p]
  \centering
  \includegraphics[width=\textwidth]{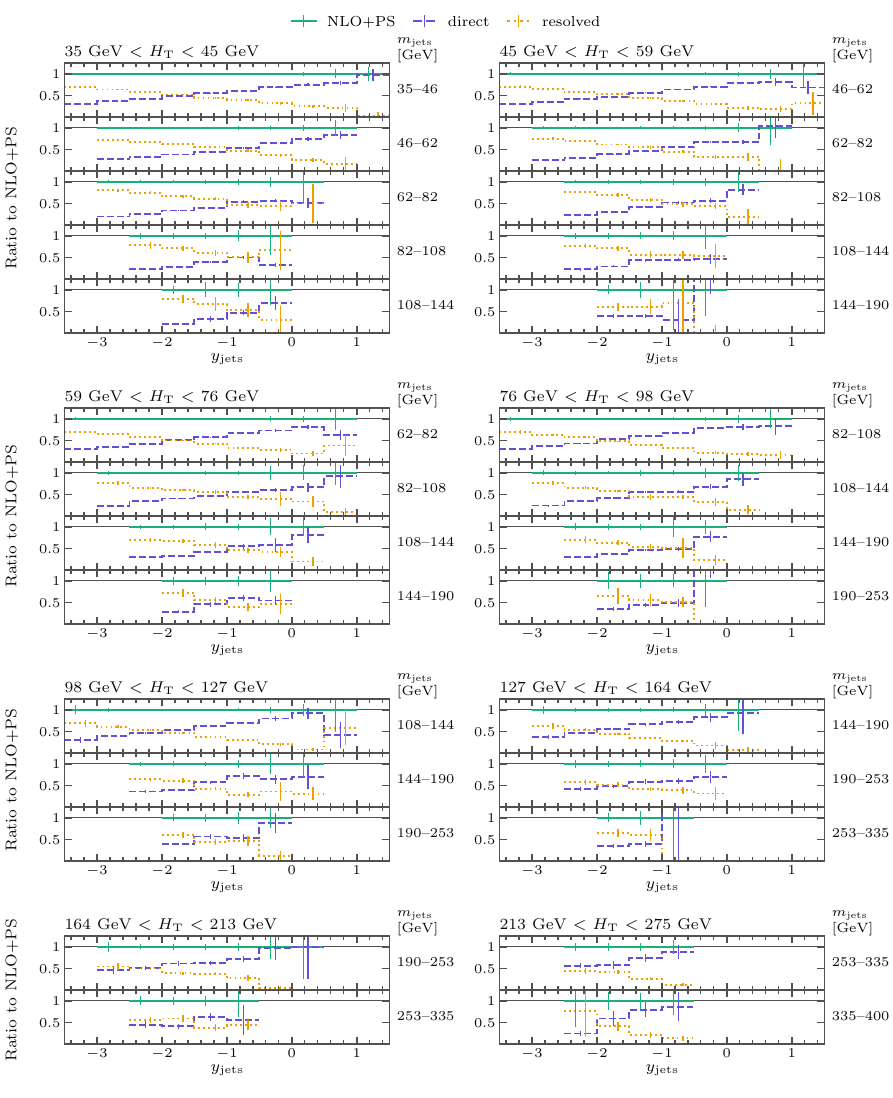}
  \caption{Direct and resolved parts of the NLO+PS prediction of figures~\ref{fig:atlas-ym-compare-1} and~\ref{fig:atlas-ym-compare-2}, as fractions of NLO+PS in each $m_\mathrm{jets}$ slice, which add up to one. Vertical bars show the MC statistical uncertainty.}
  \label{fig:atlas-ym-split}
\end{figure}

In figure~\ref{fig:atlas-ym-split} we show the (scheme-dependent) contribution of direct and resolved photon channels for the NLO+PS computation. As figures~\ref{fig:atlas-ym-compare-1} and~\ref{fig:atlas-ym-compare-2} show, the calculation describes the data well in the target-going direction, $y_\mathrm{jets} < 0$, for $H_\mathrm{T} < \SI{98}{\GeV}$, and falls somewhat below them at higher $H_\mathrm{T}$. In the photon-going direction, $y_\mathrm{jets} > 0$, which is dominated by large values of $z_\gamma$ and the direct part, it undershoots the data by about \SI{50}{\percent}. The second set of observables, shown in appendix~\ref{app:atlas-xz}, suggests that the deficit correlates more strongly with $z_\gamma$ than with $x_\mathrm{A}$. So while the small-$x$ behaviour of the nuclear PDF might play a role, cf.\ figure~\ref{fig:npdf-compare} and its discussion, we do not expect it to explain the deficit alone.

\begin{figure}[p]
  \centering
  \includegraphics[width=\textwidth]{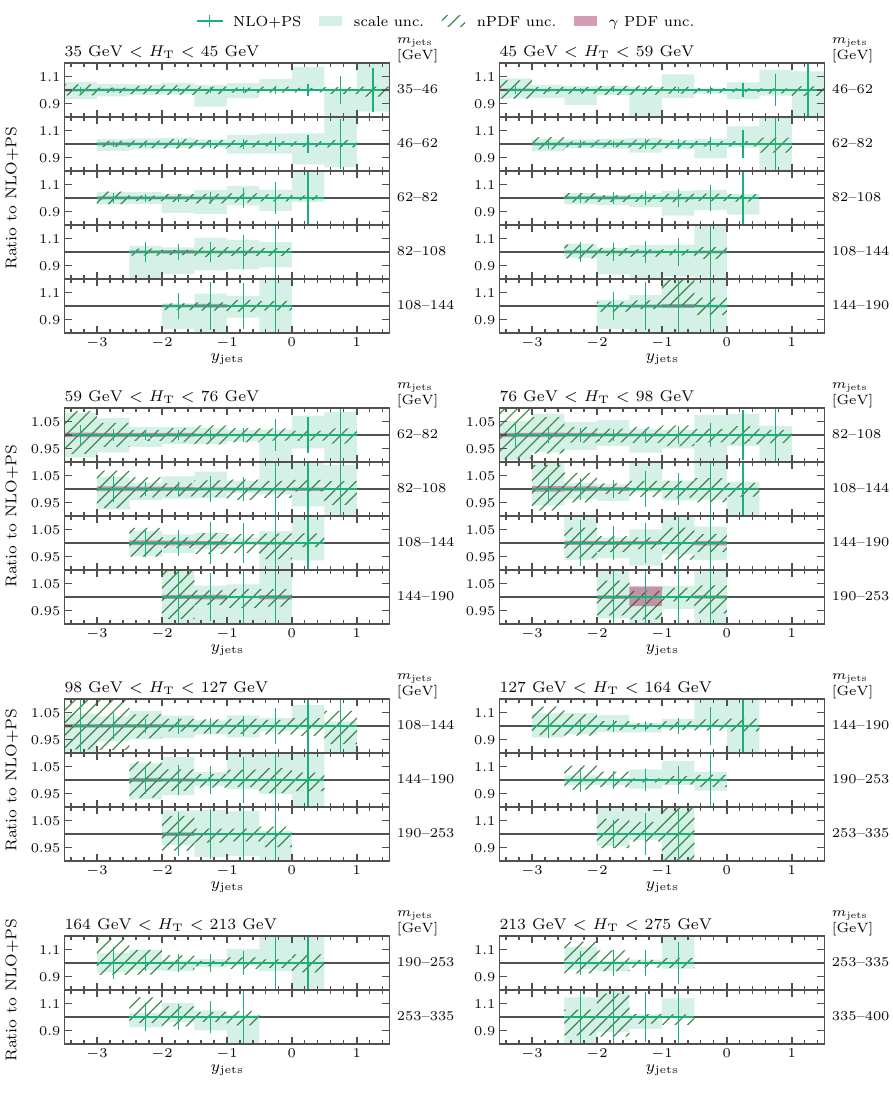}
  \caption{Scale, nuclear-PDF (\nNNPDF) and photon-PDF (\VALO) uncertainties of the NLO+PS prediction of figures~\ref{fig:atlas-ym-compare-1} and~\ref{fig:atlas-ym-compare-2}, as ratios to its central value in each $m_\mathrm{jets}$ slice. The scale uncertainty is defined as in figure~\ref{fig:atlas-ym-compare-1}, the PDF uncertainties are each the \SI{68}{\percent} interval of the replicas, and vertical bars show the MC statistical uncertainty.}
  \label{fig:atlas-ym-unc}
\end{figure}

\begin{figure}[p]
  \centering
  \includegraphics[width=\textwidth]{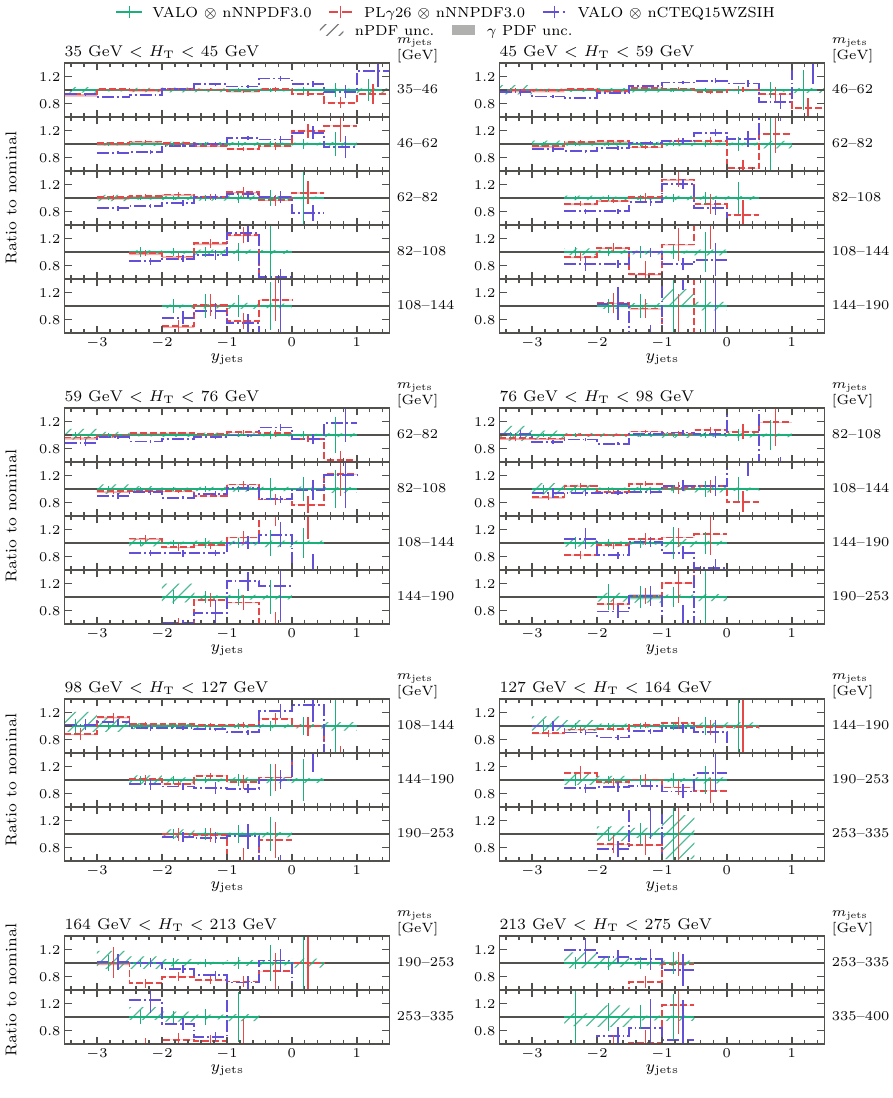}
  \caption{The NLO+PS prediction of figures~\ref{fig:atlas-ym-compare-1} and~\ref{fig:atlas-ym-compare-2} with other parton densities, as a ratio to the nominal one, with \VALO for the photon and \nNNPDF for the nucleus, in each $m_\mathrm{jets}$ slice: with \PLgamma for the photon, which changes only the resolved part, and with \nCTEQ for the nucleus. Bands show the photon-PDF uncertainties of the predictions with \VALO and \PLgamma and the nuclear-PDF uncertainty of the nominal one, each the \SI{68}{\percent} interval of the replicas, and vertical bars the MC statistical uncertainty; \nCTEQ is shown without its uncertainty.}
  \label{fig:atlas-ym-pdfs}
\end{figure}

At large $z_\gamma$, several effects play a role on the theoretical side: the photon PDF, the nuclear PDF, the parton-shower modelling, the overlap rejection and the no-breakup probability.
The photon PDF fits fix the exponent of the large-$x$ factor $(1-x)^{C_g}$ of the gluon density to $C_g = 3$, which might bias both of them. As can be seen in figure~\ref{fig:pdf-compare}, the two fits generally disagree except in this large-$x$ gluon behaviour. The resolved channels, however, contribute less than half of the cross section at large $z_\gamma$, and their photon-PDF uncertainty is small, see figures~\ref{fig:atlas-ym-unc} and~\ref{fig:atlas-ym-pdfs}, so explaining the deficit this way would require a substantially modified photon structure.
The nuclear PDF enters as well, since in the photon-going direction large $z_\gamma$ comes with small $x_\mathrm{A}$. Its replica uncertainty is small there, but with \nCTEQ, which has a larger gluon density at small $x$, the prediction increases in the photon-going direction, which reduces the deficit but does not remove it, as discussed below with figure~\ref{fig:atlas-ym-pdfs}.
Another reason might be the missing photon splitting $\gamma \to q\bar{q}$ in the initial-state parton shower; however, the deficit is also visible in the shape of the fixed-order prediction, so this cannot explain it alone. 
At large $z_\gamma$, the photon flux is concentrated at small $b_\gamma$, so these events come from collisions at small impact parameters, where the survival probability removes most of the flux, and the prediction is sensitive to the collision geometry. We checked that switching to the hard-sphere rejection only mildly changes the prediction and does not resolve the deficit; generally, the effects of overlap rejection agree with those found in ref.~\cite{Eskola:2024fhf}.
The no-breakup correction of eq.~\eqref{eq:nobreakup} is measured in the same $z_\gamma$ range in which the deficit appears, so its extrapolation beyond that range is not the cause either. 
Finally, \ATLAS observes a similar deficit in its comparison with LO \Pythia using \nCTEQ and argues that such deviations may indicate limitations in the description of the photon flux and, at fixed $z_\gamma$, deviations of the nuclear PDF~\cite{ATLAS:2024mvt}.

We quantify the uncertainties by contrasting the scale variations with the replica bands for the nuclear PDF and the photon PDF in figure~\ref{fig:atlas-ym-unc}.
Since all variations reweight the same events, they are reliable even where the MC statistics are poor.
Overall, the scale uncertainties are the largest among the three.
Of the PDF uncertainties, the photon-PDF one is negligible, about \SI{1}{\percent} at negative rapidities, corresponding to the small-$x$ region in the photon.
The nuclear PDF uncertainty amounts to around \SI{3}{\percent} in the region of small $H_\mathrm{T}$ and small jet masses, and reaches around \SI{10}{\percent} in the high-$m_\mathrm{jets}$ tail.

As figure~\ref{fig:pdf-compare} shows, the parton densities behave differently in the two photon PDF fits, and we compare predictions with the two fits in figure~\ref{fig:atlas-ym-pdfs}. The disagreement in the pure densities does not translate to discrepancy between the two in the cross section; instead, the overall behaviour seems to agree. This suggests that the two PDF fits each converge in a local minimum and that only a combined fit to DIS and jet data will resolve the tension between the parametrisations. Including jet data alone like this \ATLAS measurement does not seem to provide sufficient constraining power to discern between the two approaches, and a combined fit to DIS and jet data, as discussed in ref.~\cite{Buckley:2026tbf}, is needed to constrain the individual densities.

The choice of the nuclear PDF, in contrast, matters more than its replica band suggests. With \nCTEQ instead of \nNNPDF, also shown in figure~\ref{fig:atlas-ym-pdfs}, the cross section decreases by up to about \SI{10}{\percent} in the target-going direction and increases in the photon-going direction, by around \SI{20}{\percent} for $0<y_\mathrm{jets}<0.5$ and more at larger $y_\mathrm{jets}$. This follows the gluon density of figure~\ref{fig:npdf-compare}, which is smaller in \nCTEQ around $x=0.1$ and larger at small $x$.
The \nNNPDF replica band of figure~\ref{fig:atlas-ym-unc} therefore does not cover the difference between the two fits. In the photon-going direction, \nCTEQ reduces the deficit discussed above but does not remove it, while it describes the data slightly worse in the target-going direction.
Dedicated studies would be needed to settle whether this hints at a high constraining power of these data for nuclear PDF fits or whether other effects are dominant here.

\FloatBarrier

\subsection{Azimuthal dijet correlations by \CMS}
\label{sec:cms-dijets}

\CMS studies the azimuthal correlations of exclusive dijets in the back-to-back regime, which are considered sensitive to gluon polarisation~\cite{Hatta:2016dxp,CMS:2022lbi}. From the transverse momenta of the two leading jets one forms $\vec{Q}_\mathrm{T}=\vec{p}_{\mathrm{T},1}+\vec{p}_{\mathrm{T},2}$ and $\vec{P}_\mathrm{T}=(\vec{p}_{\mathrm{T},1}-\vec{p}_{\mathrm{T},2})/2$, with $\phi$ the azimuthal angle between them. Both selections discussed here use anti-$k_\mathrm{T}$ jets with $p_{\mathrm{T},1}>\SI{30}{\GeV}$ and $p_{\mathrm{T},2}>\SI{20}{\GeV}$, reject events with a further jet above \SI{20}{\GeV}, and require $P_\mathrm{T}>Q_\mathrm{T}$.

The \CMS measurement~\cite{CMS:2022lbi} uses \SI{0.38}{\per\nano\barn} of Pb+Pb data at $\sqrt{s_\mathrm{NN}}=\SI{5.02}{\TeV}$ recorded in 2015, with $R=0.4$, $|\eta|<2.4$ and $Q_\mathrm{T}<\SI{25}{\GeV}$. It has no neutron requirement; instead, it selects events with a large rapidity gap in the tracker and further limits activity outside the jets, using tracks, particle-flow candidates and calorimeter towers. These requirements are defined on detector-level objects, and we do not apply them, so beyond the third-jet veto our predictions do not restrict the activity outside the jets. The data are unfolded with \Rapgap to an estimate of the parton-level distributions~\cite{CMS:2022lbi}, whereas our predictions are at particle level. We compare only shapes, the normalised $\phi$ distribution and the moment $\langle\cos(2\phi)\rangle$ against $Q_\mathrm{T}$, and do not apply the no-breakup correction.

\begin{figure}[tbp]
  \centering
  \begin{subfigure}[t]{0.49\textwidth}
    \includegraphics[width=\textwidth]{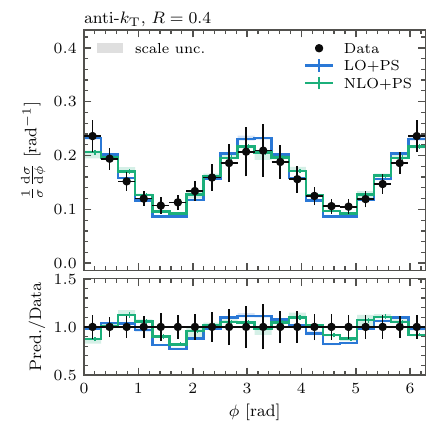}
    \caption{Normalised $\phi$ distribution}\label{fig:cms-phi-compare}
  \end{subfigure}\hfill
  \begin{subfigure}[t]{0.49\textwidth}
    \includegraphics[width=\textwidth]{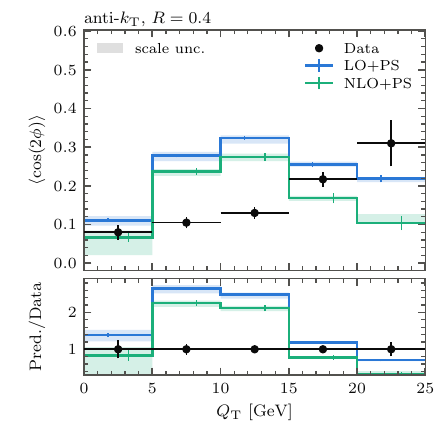}
    \caption{$\langle\cos(2\phi)\rangle$ against $Q_\mathrm{T}$}\label{fig:cms-cos2phi-qt-compare}
  \end{subfigure}
  \caption{\Sherpa LO+PS and NLO+PS predictions with scale uncertainties in the phase space of the \CMS measurement~\cite{CMS:2022lbi}, compared with its data: the normalised distribution of $\phi$ on the left and the moment $\langle\cos(2\phi)\rangle$ against $Q_\mathrm{T}$ on the right, each with the ratio to the data below.}
  \label{fig:cms-phi}
\end{figure}

We compare with the data in figure~\ref{fig:cms-phi}.
The normalised $\phi$ distribution in figure~\ref{fig:cms-phi-compare} is described within the experimental uncertainties by both LO+PS and NLO+PS. 
Hence, at the present experimental precision, gluon polarisation effects cannot be separated from the modulation generated by QCD radiation~\cite{Hatta:2021jcd}, as modelled in our predictions with unpolarised collinear parton densities and the parton shower.
In figure~\ref{fig:cms-cos2phi-qt-compare} we show the moment $\langle\cos(2\phi)\rangle$ against the momentum imbalance $Q_\mathrm{T}$.
Here, \CMS measured a steady rise of the moment towards larger $Q_\mathrm{T}$, whereas our predictions peak for $\SI{10}{\GeV}<Q_\mathrm{T}<\SI{15}{\GeV}$ and fall off beyond.
The variables can be related to the jet transverse momenta by $p_{\mathrm{T},1}^2-p_{\mathrm{T},2}^2=2\,\vec{Q}_\mathrm{T}\cdot\vec{P}_\mathrm{T}=2\,Q_\mathrm{T}P_\mathrm{T}\cos\phi$.
This relation alone does not fix the moment, but the peak around \SI{10}{\GeV} coincides with the difference of the jet thresholds of \SI{30}{\GeV} and \SI{20}{\GeV}.
The NLO correction lowers $\langle\cos(2\phi)\rangle$ in every bin.
For $\SI{5}{\GeV}<Q_\mathrm{T}<\SI{15}{\GeV}$ this brings the prediction slightly closer to the data, but above \SI{15}{\GeV} the moment falls off more steeply than at LO and moves further away from the rising data.
The direct and resolved parts and the comparison of the photon PDFs are shown in figure~\ref{fig:cms-parts} in appendix~\ref{app:cms-azimuthal}.

Why the data do not show this peak remains unclear, both in the underlying physics and in the event selection.
\CMS selects exclusive dijets, produced through a colour-neutral exchange with the nucleus, in which soft radiation is emitted by the dijet alone~\cite{Hatta:2020bgy}, and neither of the models it compared with, \Rapgap~\cite{Jung:1993gf} and a soft-gluon resummation~\cite{Hatta:2020bgy}, describes the full $Q_\mathrm{T}$ dependence~\cite{CMS:2022lbi}.
Presumably, diffractive production modes play a significant role in this measurement through the rapidity-gap requirement.
However, diffractive factorisation is broken in hadronic collisions~\cite{Collins:1997sr,CDF:2000rua}, so a consistent calculation would need progress in understanding this regime at the \LHC.

\begin{figure}[tbp]
  \centering
  \begin{subfigure}[t]{0.49\textwidth}
    \includegraphics[width=\textwidth]{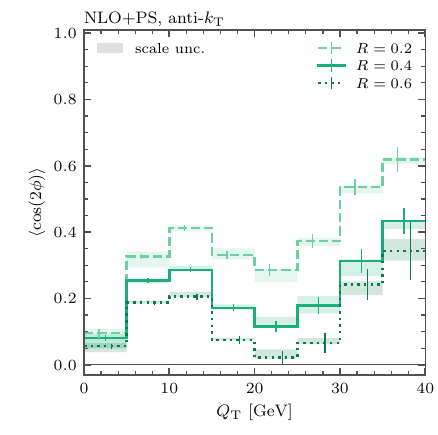}
    \caption{NLO+PS for three jet radii}\label{fig:cms26-r04-cos2phi}
  \end{subfigure}\hfill
  \begin{subfigure}[t]{0.49\textwidth}
    \includegraphics[width=\textwidth]{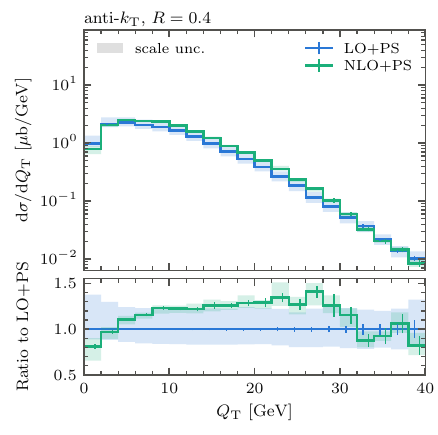}
    \caption{LO+PS and NLO+PS}\label{fig:cms26-r04-qt}
  \end{subfigure}
  \caption{\Sherpa predictions with scale uncertainties in the prospective selection. The left panel shows the moment $\langle\cos(2\phi)\rangle$ against $Q_\mathrm{T}$ at NLO+PS for $R=0.2$, $0.4$ and $0.6$, the right panel the cross section differential in $Q_\mathrm{T}$ at LO+PS and NLO+PS for $R=0.4$, with the ratio to LO+PS below.}
  \label{fig:cms26-r04}
\end{figure}

A follow-up measurement could extend this analysis to a broader kinematic range and several jet radii, and isolate photon--nucleus interactions with neutron tagging instead of rapidity gaps. For such a measurement we give predictions in a prospective selection at $\sqrt{s_\mathrm{NN}}=\SI{5.02}{\TeV}$, which keeps the jet cuts above but extends the acceptance to $|\eta|<3$ and $Q_\mathrm{T}<\SI{40}{\GeV}$, with the jet radii $R=0.2$, 0.4 and 0.6, and requires, just like \ATLAS, $0n$ on the side of the photon emitter and $Xn$ on the side of the target. We show the moment $\langle\cos(2\phi)\rangle$ and the cross section, each as a function of $Q_\mathrm{T}$.

This selection shares its neutron topology, collision system and energy with the \ATLAS measurement, so we apply eq.~\eqref{eq:nobreakup} here as well, with $z_\gamma$ computed from the dijet system at each jet radius. No fit exists for this selection itself, so the correction relies on the no-breakup probability carrying over from \ATLAS. This is supported by the \ATLAS finding that breakup of the emitter is insensitive to the nature of the hard scattering~\cite{ATLAS:2024mvt}. The different jet cuts should thus enter mainly through the $z_\gamma$ range they select. While \ATLAS uses all jets above \SI{15}{\GeV}, here we form $z_\gamma$ from the two leading jets. Since the correction depends on $z_\gamma$, it also does not cancel in the moments, as a constant factor would. With these caveats, our predictions are comparable to a measurement in this selection.

Extending the range to $Q_\mathrm{T}<\SI{40}{\GeV}$ in the prospective selection, we show the same moment $\langle\cos(2\phi)\rangle$ at NLO+PS for three jet radii and the $Q_\mathrm{T}$ spectrum for $R=0.4$ in figures~\ref{fig:cms26-r04-cos2phi} and~\ref{fig:cms26-r04-qt}.
In the former, the moment shows the same peak at all three radii, followed by a minimum for $\SI{20}{\GeV}<Q_\mathrm{T}<\SI{25}{\GeV}$, above which the rise of the moment is qualitatively recovered.
The minimum is kinematic, as above $Q_\mathrm{T}\approx\SI{25}{\GeV}$ the requirement $P_\mathrm{T}>Q_\mathrm{T}$ supersedes the jet thresholds for a growing range of $\phi$, so that their effect fades.
As in the \CMS selection, NLO+PS yields smaller values of $\langle\cos(2\phi)\rangle$ than LO+PS in every $Q_\mathrm{T}$ bin, see figure~\ref{fig:cms26-cos2phi-qt-compare} in appendix~\ref{app:cms-azimuthal}.
The moment grows as the jet radius decreases, in every $Q_\mathrm{T}$ bin, for example from $-0.03$ at $R=0.6$ to $0.29$ at $R=0.2$ for $\SI{20}{\GeV}<Q_\mathrm{T}<\SI{25}{\GeV}$.
This is expected if the modulation is generated by soft radiation outside the jet cones~\cite{Hatta:2020bgy}, whereas gluon polarisation is a property of the nucleus, and its contribution should depend only weakly on $R$.
Measurements at several jet radii can thus help to separate the two and are needed to decide whether the agreement improves towards larger momentum imbalances and with the different selection criteria.

The $Q_\mathrm{T}$ spectrum shows a large NLO correction: the ratio of NLO+PS to LO+PS reaches about 1.5 around $Q_\mathrm{T}=\SI{15}{\GeV}$, and the scale-uncertainty bands do not overlap between about \SI{8}{\GeV} and \SI{28}{\GeV}.
The scale variation of LO+PS thus underestimates its uncertainty, and NLO accuracy is required for a reliable prediction of this observable.

\FloatBarrier

\subsection{Photonuclear \texorpdfstring{$\mathrm{D}^0$}{D0} production by \CMS}
\label{sec:cms-d0}

\CMS measured photonuclear $\mathrm{D}^0$ production in ultra-peripheral Pb+Pb collisions at $\sqrt{s_\mathrm{NN}}=\SI{5.36}{\TeV}$, using \SI{1.34}{\per\nano\barn} of data recorded in 2023~\cite{CMS:2025jjx}. Events must have at least one neutron in the ZDC on one side and none on the other, the side of the photon emitter. $\mathrm{D}^0$~mesons are reconstructed in the decay to $\mathrm{K}\pi$.

The observable is the differential cross section $\mathrm{d}^2\sigma/\mathrm{d}y\,\mathrm{d}p_\mathrm{T}$, averaged over $\mathrm{D}^0$ and $\bar{\mathrm{D}}^0$, and including both prompt and non-prompt mesons, with $y$ positive in the photon direction. It is given inclusively for $|y|<1$ at $\SI{2}{\GeV}<p_\mathrm{T}<\SI{5}{\GeV}$, and differentially in $|y|<2$ at $\SI{5}{\GeV}<p_\mathrm{T}<\SI{8}{\GeV}$ and $\SI{8}{\GeV}<p_\mathrm{T}<\SI{12}{\GeV}$.

As this measurement also requires $0n$ on the emitter, we apply eq.~\eqref{eq:nobreakup} here too. With no jets to form $z_\gamma$, we take the sum of $E+p_z$ over the final state, divided by $\sqrt{s_\mathrm{NN}}$. This carries the fit further than for the dijets, from jet production at \SI{5.02}{\TeV} to $\mathrm{D}^0$ production at \SI{5.36}{\TeV} and at lower hard scales. The \ATLAS finding that breakup is insensitive to the hard scattering motivates this, and the predictions compared with the data in ref.~\cite{CMS:2025jjx} also correct for the survival of the emitter~\cite{Cacciari:2025tgr}. 

As noted in section~\ref{sec:setup}, we compute the cross section at NLO in the 3-flavour scheme. However, we use the \PLgamma set for the photon and the \nNNPDF set for the lead nucleus, which use the 4- and 5-flavour schemes, respectively. Hence, due to the inconsistent flavour schemes, our computation is not strictly NLO-accurate.
We take mass effects into account, and the parton shower resums logarithms of $p_\mathrm{T}/m_Q$ at leading-logarithmic accuracy through the massive splittings, which ref.~\cite{Cacciari:2025tgr} resums at next-to-leading logarithmic accuracy in the FONLL approach. Our computation is complementary to that calculation in that we model the formation of $\mathrm{D}^0$ mesons with cluster hadronisation, whereas ref.~\cite{Cacciari:2025tgr} uses a fragmentation function.

\begin{figure}[tbp]
  \centering
  \begin{subfigure}[t]{\textwidth}
    \includegraphics[width=\textwidth]{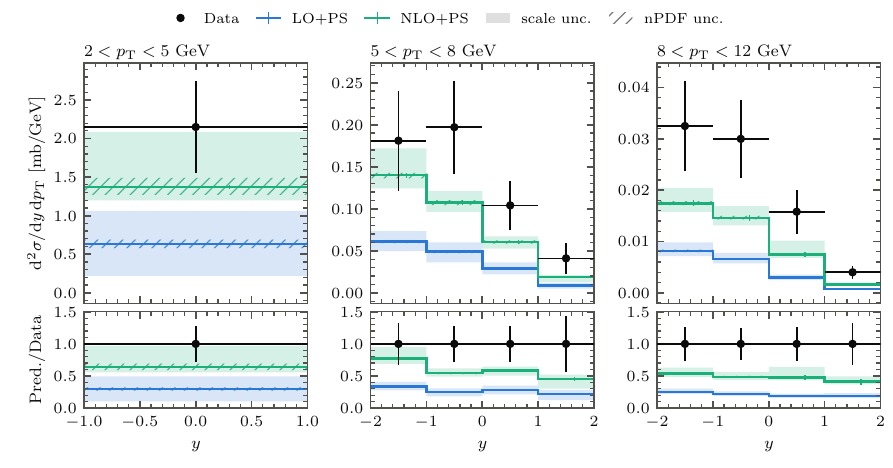}
    \caption{LO+PS and NLO+PS}\label{fig:cms-d0-compare}
  \end{subfigure}\\[1ex]
  \begin{subfigure}[t]{\textwidth}
    \includegraphics[width=\textwidth]{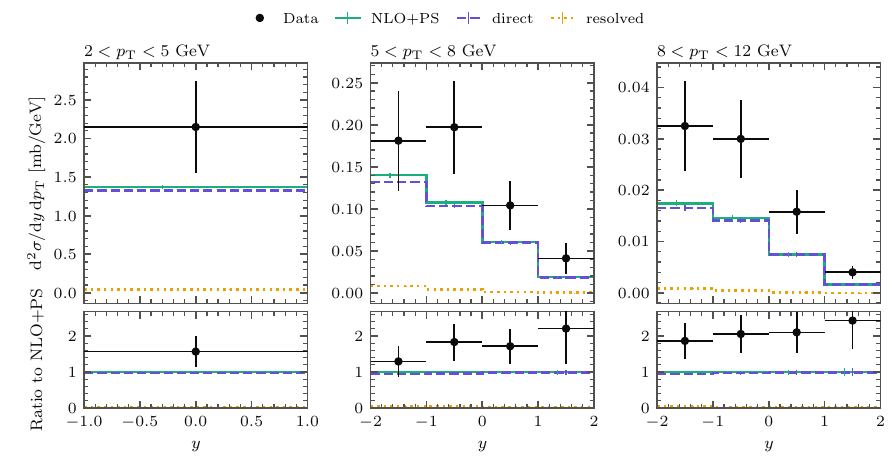}
    \caption{Direct and resolved parts}\label{fig:cms-d0-split}
  \end{subfigure}
  \caption{\Sherpa predictions for the $\mathrm{D}^0$ cross section $\mathrm{d}^2\sigma/\mathrm{d}y\,\mathrm{d}p_\mathrm{T}$ against $y$ in three $p_\mathrm{T}$ slices, compared with the \CMS data. Panel~(a) shows LO+PS and NLO+PS with scale and nuclear-PDF uncertainties, defined as in figures~\ref{fig:atlas-ym-compare-1} and~\ref{fig:atlas-ym-unc}, panel~(b) the direct and resolved parts of NLO+PS, which add up to it. Unlike for the jets, the resolved part uses the \PLgamma photon PDF. Vertical bars show the MC statistical uncertainty. Lower panels give the ratio to the data in (a) and to NLO+PS in (b).}
  \label{fig:cms-d0}
\end{figure}

Comparing LO+PS and NLO+PS in figure~\ref{fig:cms-d0-compare}, we find that LO+PS lies at \SIrange{20}{35}{\percent} of the data, and that the NLO corrections raise the cross section by a factor of 2.1 to 2.5, to \SIrange{40}{80}{\percent} of the data.
Towards higher transverse momenta, the scale uncertainties shrink and the agreement with data deteriorates. We suspect that this is a consequence of the inconsistent flavour schemes: at low scales, the heavy-quark contributions are negligible, but going towards higher scales heavy-quark densities are generated in the evolution and the impact of the flavour-scheme choice is more pronounced. The nuclear PDF uncertainties stay well below the scale uncertainties. They are largest in the lowest $p_\mathrm{T}$ bin, at about \SI{8}{\percent}, where the smallest $x_\mathrm{A}$ are probed.

In figure~\ref{fig:cms-d0-split}, we show the split into the direct and resolved channels. The cross section is dominated by photon--gluon fusion in the direct channel, while the resolved channels contribute at most a few percent throughout the phase space.

\FloatBarrier

\section{Conclusions}
\label{sec:conclusions}

We present the first computation of photonuclear jet and heavy-flavour production in ultra-peripheral collisions at NLO in QCD matched to the parton shower, including direct and resolved photons.
We compute the photon flux and the transverse position of the struck parton from the same Woods--Saxon density, retaining the full dependence on the impact parameter, and weight each event with the optical-Glauber survival probability to remove collisions with hadronic interactions between the nuclei.

We compare our calculation against the \ATLAS measurement of photonuclear jets, triple-differential in $(H_\mathrm{T},y_\mathrm{jets},m_\mathrm{jets})$ and $(H_\mathrm{T},x_\mathrm{A},z_\gamma)$, and observe large NLO corrections as well as large effects from the parton shower: NLO+PS lies about \SI{30}{\percent} above LO+PS, and fixed-order NLO about \SI{50}{\percent} above NLO+PS.
At NLO+PS the agreement with the data generally improves, but a deficit of up to \SI{50}{\percent} remains in the photon-going direction, which correlates with $z_\gamma$.
The scale uncertainties dominate, while the replica uncertainties of the nuclear and photon PDFs stay below about \SI{10}{\percent} and \SI{1}{\percent}, respectively.
Changing the nuclear PDF to \nCTEQ, which differs from \nNNPDF by more than its replica uncertainty, reduces the deficit but does not remove it, while the photon PDF has little effect.
None of the overlap rejection, the no-breakup correction, a bias in the photon-PDF parametrisation or the missing $\gamma\to q\bar{q}$ splitting in the shower accounts for the deficit alone, so no single cause can be pointed out.

We further compare against the \CMS measurement of azimuthal correlations in exclusive dijets, selected with rapidity gaps.
While the normalised $\phi$ distribution is described by LO+PS and NLO+PS within the experimental uncertainties, so that gluon polarisation effects cannot yet be separated from the modulation generated by QCD radiation, the moment $\langle\cos(2\phi)\rangle$ as a function of the momentum imbalance $Q_\mathrm{T}$ does not agree with the data: our predictions peak around $Q_\mathrm{T}=\SI{10}{\GeV}$, close to the difference of the jet thresholds, whereas the data rise steadily.
Whether this originates in the underlying physics, such as diffractive contributions selected by the rapidity gap, or in the event selection remains unclear.
We provide predictions in a prospective selection for a follow-up measurement with neutron tagging, an extended $Q_\mathrm{T}$ range and several jet radii.
There, the moment grows as the jet radius decreases, as expected for a modulation generated by soft radiation, so that measurements at several radii can help to separate it from gluon polarisation.
The $Q_\mathrm{T}$ spectrum receives large NLO corrections.

Lastly, we compute heavy-flavour production with massive charm and bottom quarks at NLO+PS and compare with the \CMS measurement of $\mathrm{D}^0$ production.
The process is dominated by photon--gluon fusion in the direct part, and the NLO corrections increase the cross section by more than a factor of two.
At small $p_\mathrm{T}$ the prediction agrees with the measurement within the scale uncertainties, while towards larger $p_\mathrm{T}$ it falls to about half of the data, which we tentatively attribute to the lack of 3-flavour photon and nuclear PDFs consistent with the matrix elements.

Our implementation will be publicly available in \Sherpa~3.1.
It is not restricted to the final states studied here and extends to photon--photon collisions as well.
Since the position of the struck parton is sampled explicitly, impact-parameter-dependent nuclear modifications of the parton densities, as observed by \ATLAS~\cite{ATLAS:2026sct}, could be included, and the no-breakup probability of the emitter could be computed in impact-parameter space instead of being taken from a fit.
On the side of the parton densities, a combined fit of the photon PDFs to DIS and jet data and heavy-flavour schemes consistent between photon, nucleus and matrix elements are needed to exploit the precision of upcoming measurements.

\section*{Acknowledgments}

PM has been supported by the
Swiss National Science Foundation (SNSF) under contract 240015 and by the European Research Council
(ERC) under the European Union’s Horizon 2020 research and innovation programme grant agreement
101019620 (ERC Advanced Grant TOPUP).

\appendix

\section{Photonuclear jet production by ATLAS: differential in \texorpdfstring{$x_\mathrm{A}$ and $z_\gamma$}{xA and z-gamma}}
\label{app:atlas-xz}

\begin{figure}[p]
  \centering
  \includegraphics[width=\textwidth]{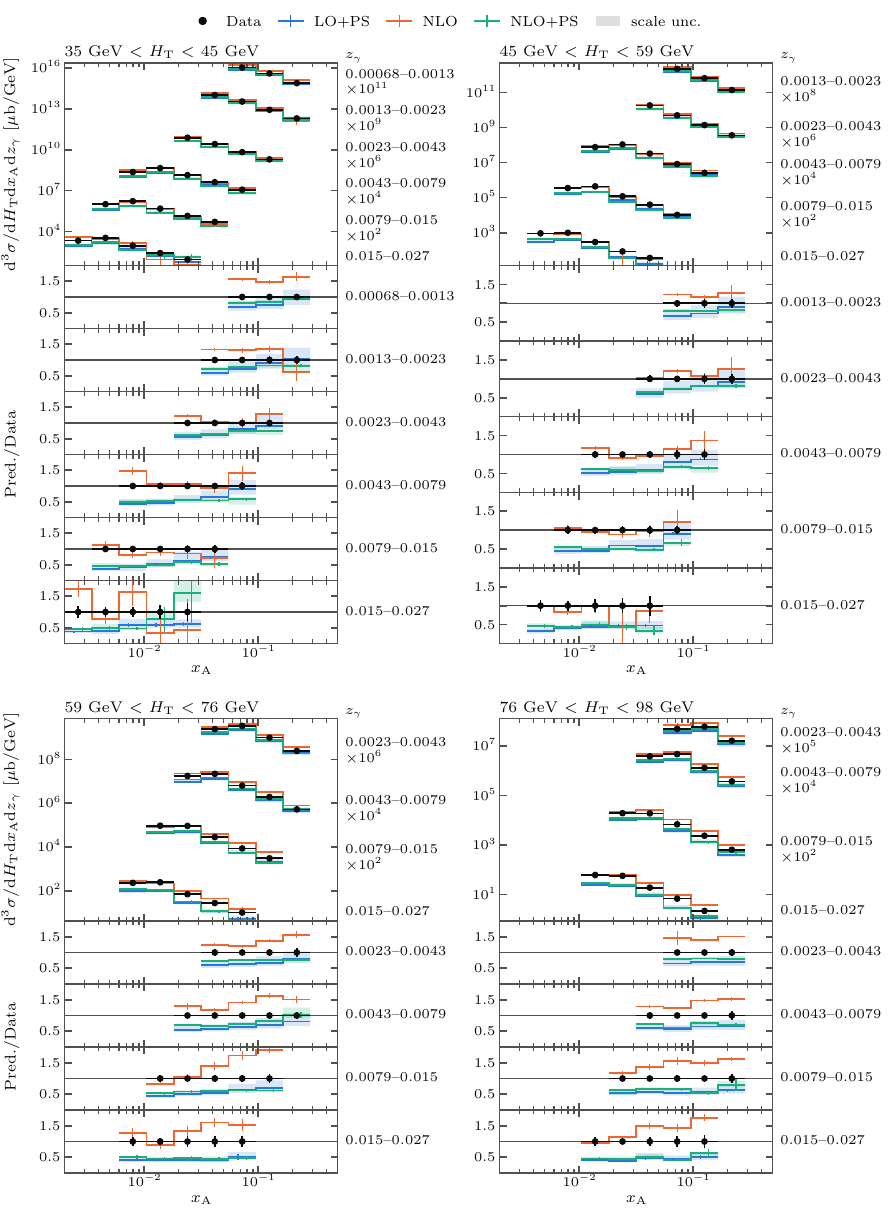}
  \caption{As figure~\ref{fig:atlas-ym-compare-1}, for the cross section differential in $H_\mathrm{T}$, $x_\mathrm{A}$ and $z_\gamma$, against $x_\mathrm{A}$ in $z_\gamma$ slices, for $\SI{35}{\GeV}<H_\mathrm{T}<\SI{98}{\GeV}$.}
  \label{fig:atlas-xz-compare-1}
\end{figure}

\begin{figure}[p]
  \centering
  \includegraphics[width=\textwidth]{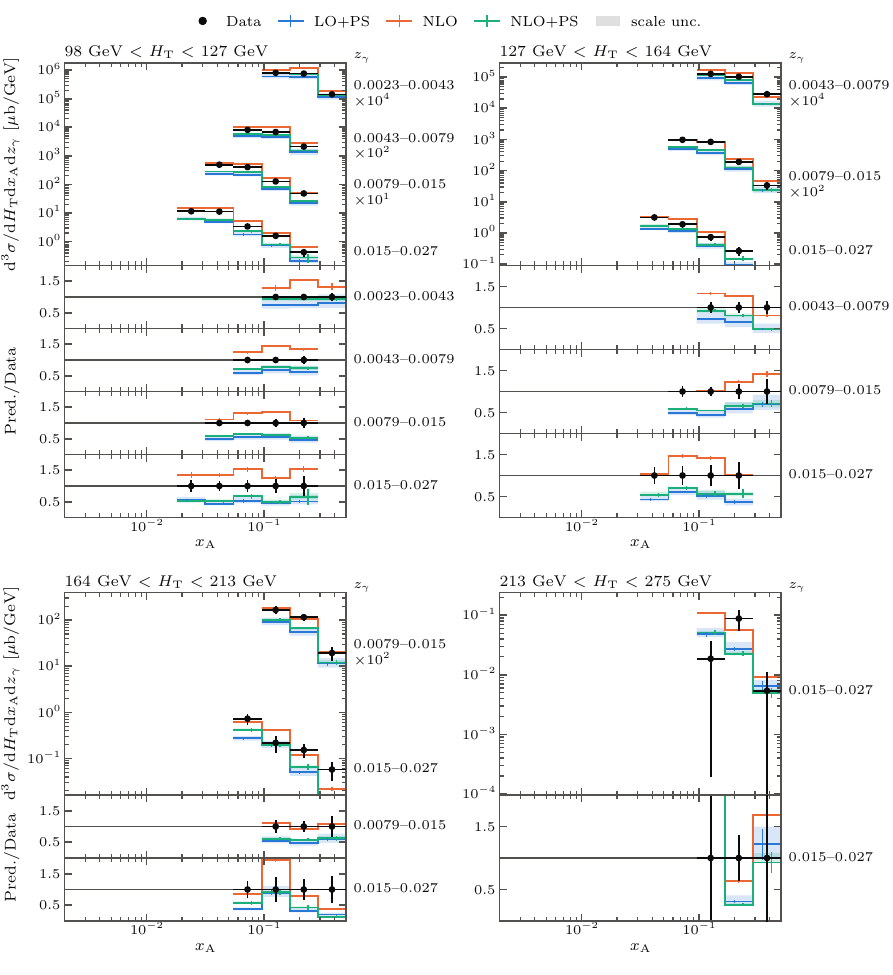}
  \caption{As figure~\ref{fig:atlas-xz-compare-1}, for $\SI{98}{\GeV}<H_\mathrm{T}<\SI{275}{\GeV}$.}
  \label{fig:atlas-xz-compare-2}
\end{figure}

\begin{figure}[p]
  \centering
  \includegraphics[width=\textwidth]{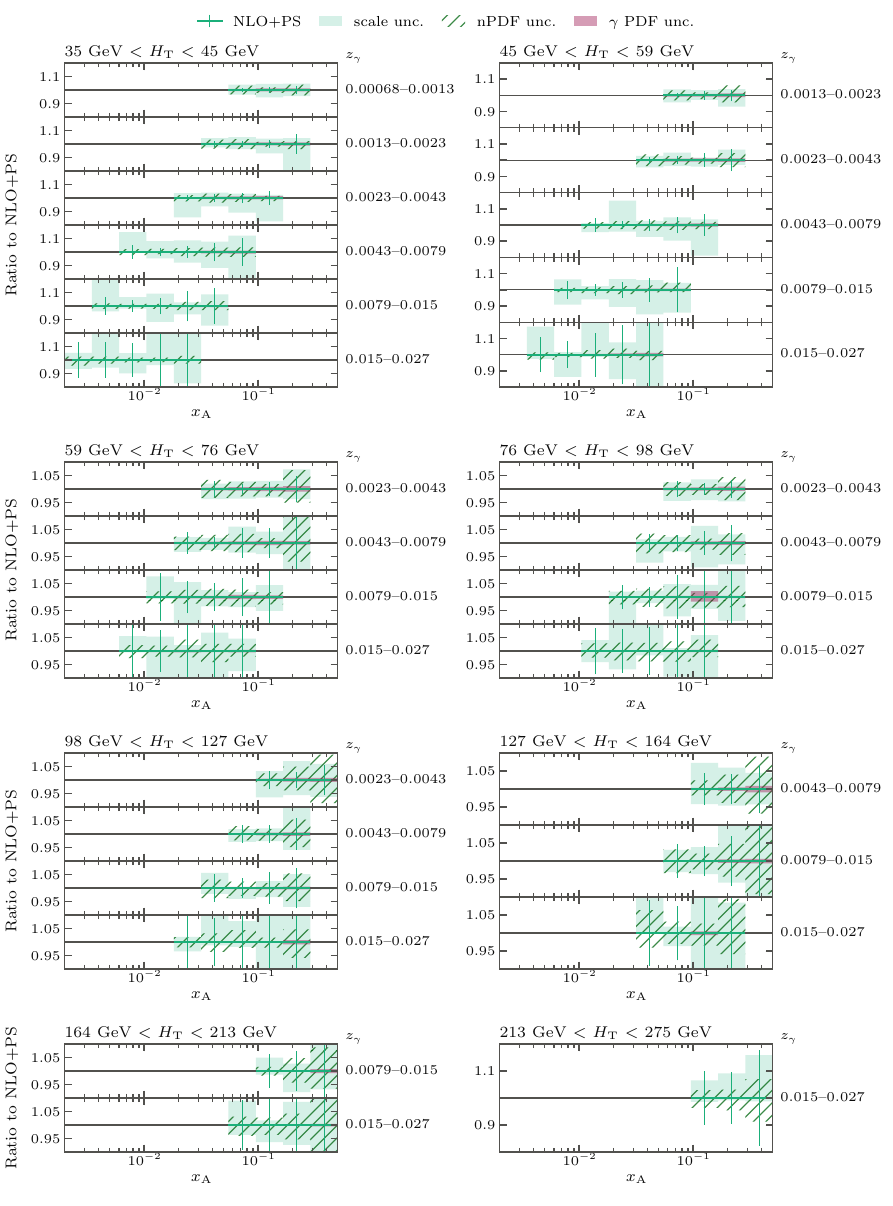}
  \caption{As figure~\ref{fig:atlas-ym-unc}, for the NLO+PS prediction of figures~\ref{fig:atlas-xz-compare-1} and~\ref{fig:atlas-xz-compare-2}, against $x_\mathrm{A}$ in $z_\gamma$ slices.}
  \label{fig:atlas-xz-unc}
\end{figure}

\begin{figure}[p]
  \centering
  \includegraphics[width=\textwidth]{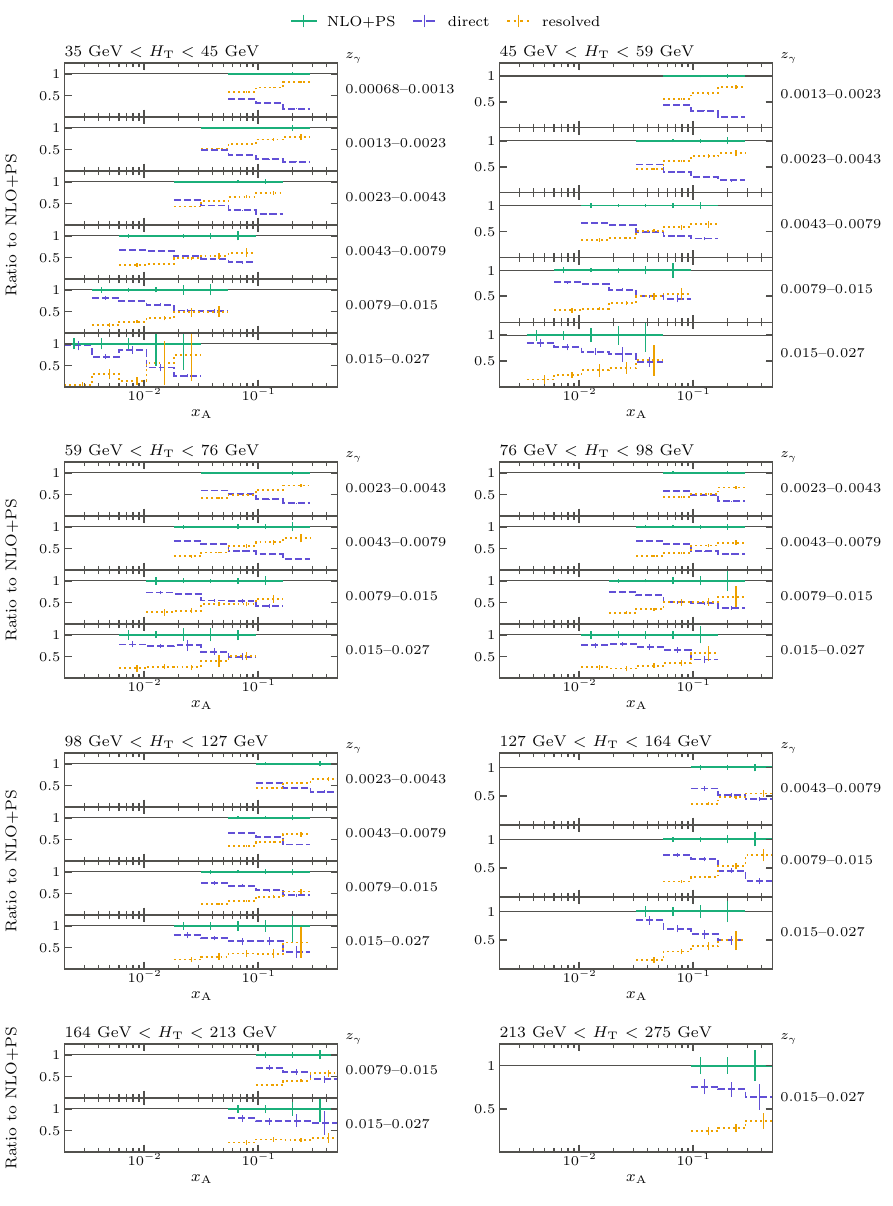}
  \caption{As figure~\ref{fig:atlas-ym-split}, for the NLO+PS prediction of figures~\ref{fig:atlas-xz-compare-1} and~\ref{fig:atlas-xz-compare-2}, against $x_\mathrm{A}$ in $z_\gamma$ slices.}
  \label{fig:atlas-xz-split}
\end{figure}

\begin{figure}[p]
  \centering
  \includegraphics[width=\textwidth]{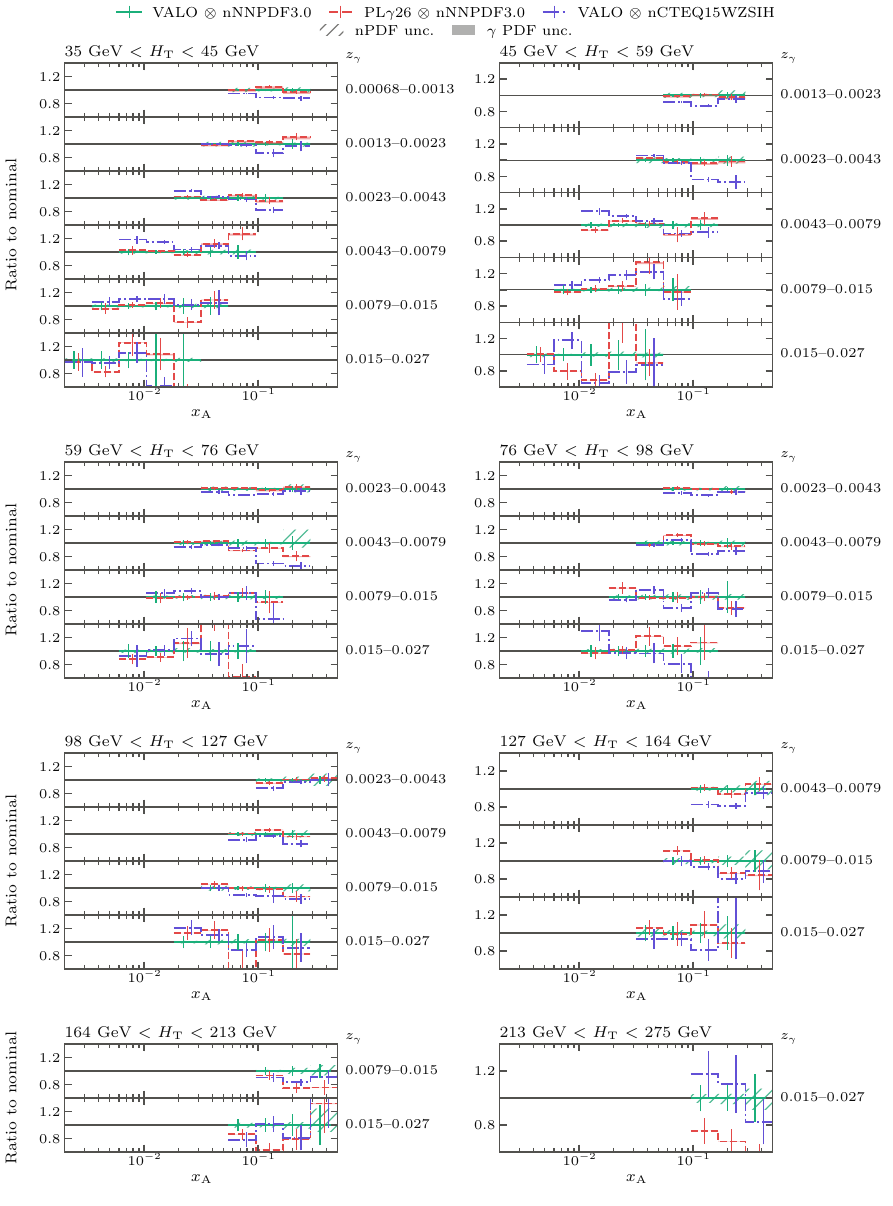}
  \caption{As figure~\ref{fig:atlas-ym-pdfs}, for the NLO+PS prediction of figures~\ref{fig:atlas-xz-compare-1} and~\ref{fig:atlas-xz-compare-2}, against $x_\mathrm{A}$ in $z_\gamma$ slices.}
  \label{fig:atlas-xz-pdfs}
\end{figure}

Figures~\ref{fig:atlas-xz-compare-1}--\ref{fig:atlas-xz-pdfs} show the second set of \ATLAS observables, the cross section differential in $H_\mathrm{T}$, $x_\mathrm{A}$ and $z_\gamma$, against $x_\mathrm{A}$ in slices of $z_\gamma$. As for the first set in section~\ref{sec:atlas}, we give the comparison with the data, for $\SI{35}{\GeV}<H_\mathrm{T}<\SI{98}{\GeV}$ and $\SI{98}{\GeV}<H_\mathrm{T}<\SI{275}{\GeV}$ in figures~\ref{fig:atlas-xz-compare-1} and~\ref{fig:atlas-xz-compare-2}, then the uncertainties of NLO+PS, its direct and resolved parts and the comparison of photon and nuclear PDFs, in figures~\ref{fig:atlas-xz-unc}--\ref{fig:atlas-xz-pdfs}.

\section{Azimuthal dijet correlations: further predictions}
\label{app:cms-azimuthal}

\begin{figure}[tbp]
  \centering
  \begin{subfigure}[t]{0.49\textwidth}
    \includegraphics[width=\textwidth]{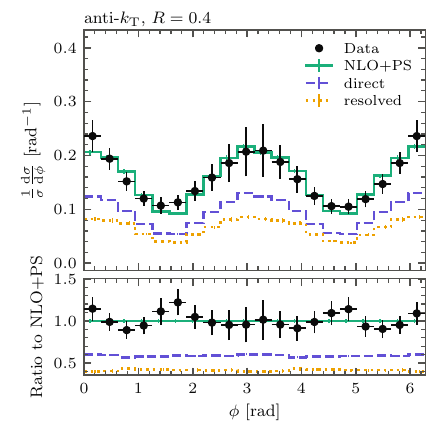}
    \caption{Direct and resolved parts}\label{fig:cms-phi-split}
  \end{subfigure}\hfill
  \begin{subfigure}[t]{0.49\textwidth}
    \includegraphics[width=\textwidth]{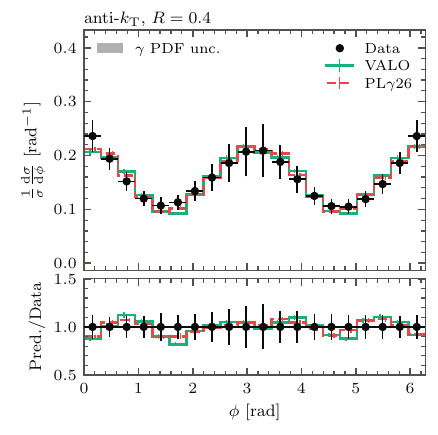}
    \caption{Photon PDFs}\label{fig:cms-phi-plgamma}
  \end{subfigure}\\[1ex]
  \begin{subfigure}[t]{0.49\textwidth}
    \includegraphics[width=\textwidth]{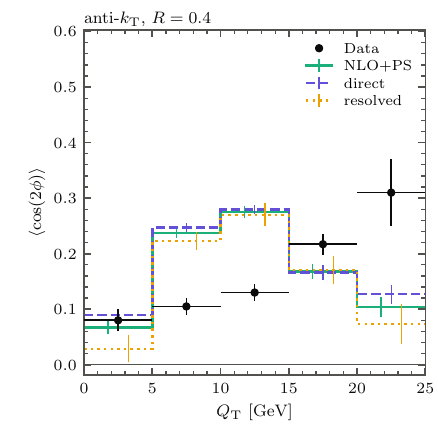}
    \caption{Direct and resolved parts}\label{fig:cms-cos2phi-qt-split}
  \end{subfigure}\hfill
  \begin{subfigure}[t]{0.49\textwidth}
    \includegraphics[width=\textwidth]{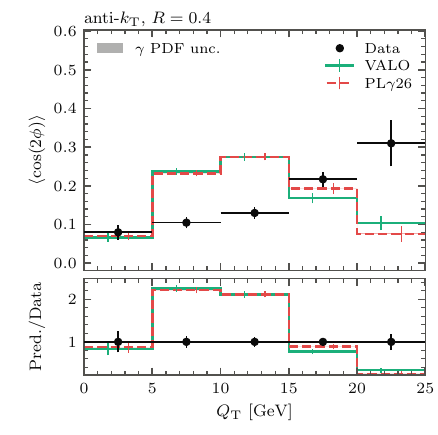}
    \caption{Photon PDFs}\label{fig:cms-cos2phi-qt-plgamma}
  \end{subfigure}
  \caption{\Sherpa NLO+PS predictions for the normalised distribution of $\phi$ (top) and the moment $\langle\cos(2\phi)\rangle$ against $Q_\mathrm{T}$ (bottom) in the phase space of the \CMS measurement~\cite{CMS:2022lbi}, compared with its data. The left panels show the direct and resolved parts of NLO+PS: for $\phi$ scaled to their shares of the cross section, so that they add up to NLO+PS, with the ratio to NLO+PS below, and for $\langle\cos(2\phi)\rangle$ each as its own mean, so that they do not add up to NLO+PS. The right panels compare the \VALO and \PLgamma photon PDFs, which differ only in the resolved part, each with its replica band, and give the ratio to the data below.}
  \label{fig:cms-parts}
\end{figure}

Figure~\ref{fig:cms-parts} complements figure~\ref{fig:cms-phi} for the \CMS measurement~\cite{CMS:2022lbi} with the direct and resolved parts of NLO+PS and the comparison of the two photon PDFs.

\begin{figure}[tbp]
  \centering
  \begin{subfigure}[t]{0.49\textwidth}
    \includegraphics[width=\textwidth]{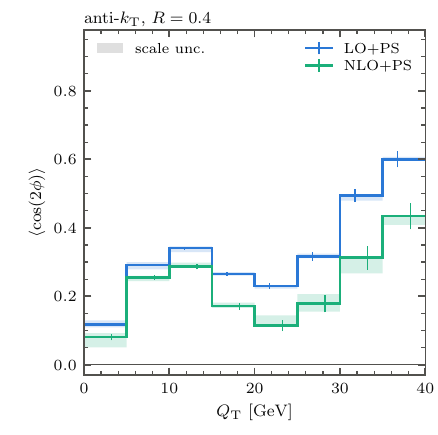}
    \caption{LO+PS and NLO+PS}\label{fig:cms26-cos2phi-qt-compare}
  \end{subfigure}\hfill
  \begin{subfigure}[t]{0.49\textwidth}
    \includegraphics[width=\textwidth]{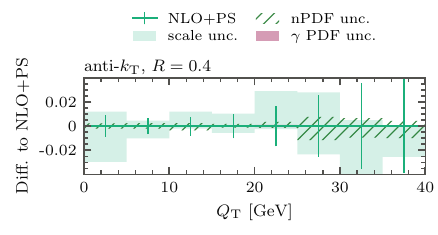}
    \caption{NLO+PS uncertainties}\label{fig:cms26-cos2phi-qt-unc}
  \end{subfigure}\\[1ex]
  \begin{subfigure}[t]{0.49\textwidth}
    \includegraphics[width=\textwidth]{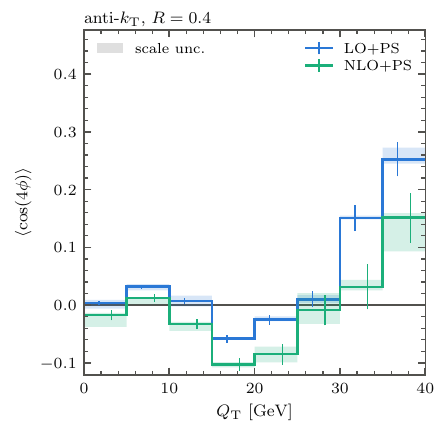}
    \caption{LO+PS and NLO+PS}\label{fig:cms26-cos4phi-qt-compare}
  \end{subfigure}\hfill
  \begin{subfigure}[t]{0.49\textwidth}
    \includegraphics[width=\textwidth]{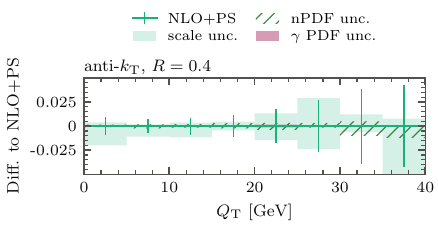}
    \caption{NLO+PS uncertainties}\label{fig:cms26-cos4phi-qt-unc}
  \end{subfigure}
  \caption{\Sherpa predictions for the moments $\langle\cos(2\phi)\rangle$ (top) and $\langle\cos(4\phi)\rangle$ (bottom) against $Q_\mathrm{T}$ with $R=0.4$, in the prospective selection. The left panels show LO+PS and NLO+PS with scale uncertainties, the right panels the scale, nuclear-PDF and photon-PDF uncertainties of NLO+PS as differences to its central value, defined as in figures~\ref{fig:atlas-ym-compare-1} and~\ref{fig:atlas-ym-unc}.}
  \label{fig:cms26-r04-prediction}
\end{figure}

\begin{figure}[tbp]
  \centering
  \begin{subfigure}[t]{0.49\textwidth}
    \includegraphics[width=\textwidth]{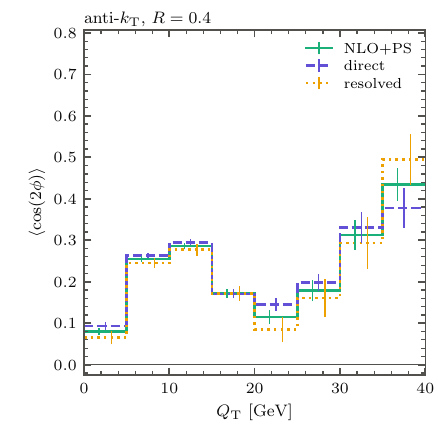}
    \caption{Direct and resolved parts}\label{fig:cms26-cos2phi-qt-split}
  \end{subfigure}\hfill
  \begin{subfigure}[t]{0.49\textwidth}
    \includegraphics[width=\textwidth]{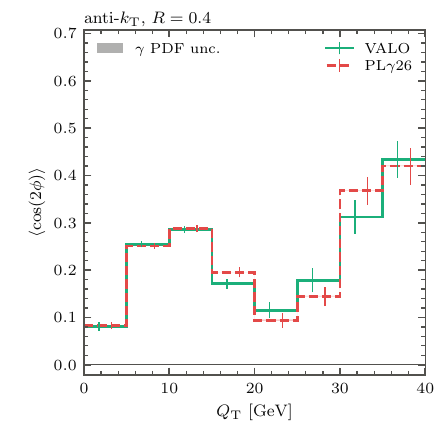}
    \caption{Photon PDFs}\label{fig:cms26-cos2phi-qt-plgamma}
  \end{subfigure}\\[1ex]
  \begin{subfigure}[t]{0.49\textwidth}
    \includegraphics[width=\textwidth]{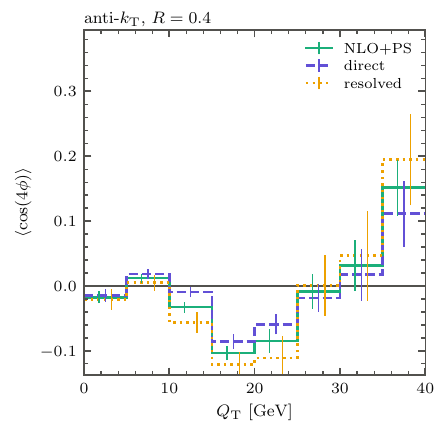}
    \caption{Direct and resolved parts}\label{fig:cms26-cos4phi-qt-split}
  \end{subfigure}\hfill
  \begin{subfigure}[t]{0.49\textwidth}
    \includegraphics[width=\textwidth]{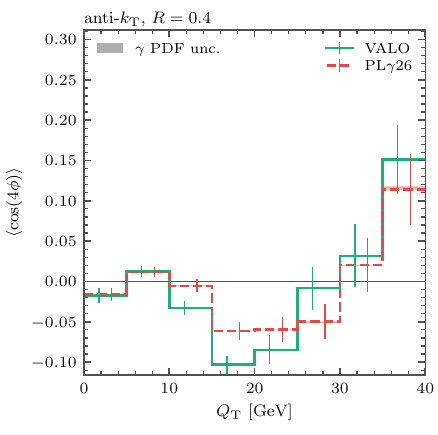}
    \caption{Photon PDFs}\label{fig:cms26-cos4phi-qt-plgamma}
  \end{subfigure}
  \caption{As figure~\ref{fig:cms26-r04-prediction}. The left panels show the direct and resolved parts of NLO+PS, each as its own mean, so they do not add up to NLO+PS. The right panels compare the \VALO and \PLgamma photon PDFs, each with its replica band.}
  \label{fig:cms26-r04-parts}
\end{figure}

\begin{figure}[tbp]
  \centering
  \begin{subfigure}[t]{0.49\textwidth}
    \includegraphics[width=\textwidth]{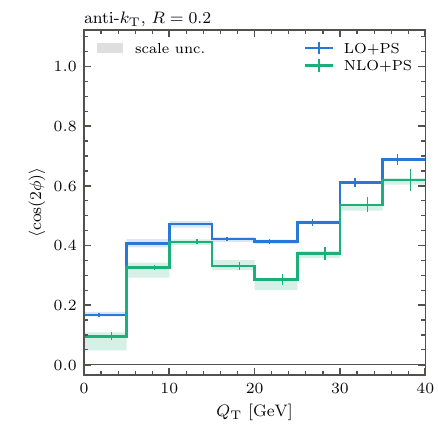}
    \caption{LO+PS and NLO+PS}\label{fig:cms26-cos2phi-qt-r02-compare}
  \end{subfigure}\hfill
  \begin{subfigure}[t]{0.49\textwidth}
    \includegraphics[width=\textwidth]{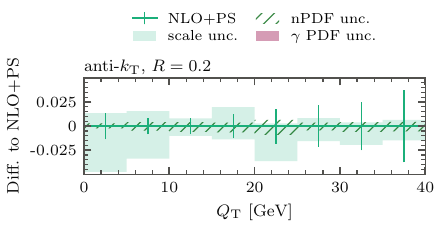}
    \caption{NLO+PS uncertainties}\label{fig:cms26-cos2phi-qt-r02-unc}
  \end{subfigure}\\[1ex]
  \begin{subfigure}[t]{0.49\textwidth}
    \includegraphics[width=\textwidth]{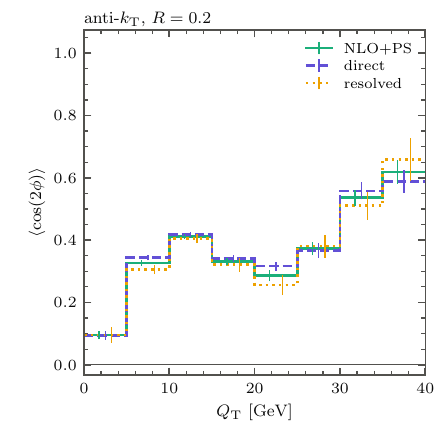}
    \caption{Direct and resolved parts}\label{fig:cms26-cos2phi-qt-r02-split}
  \end{subfigure}\hfill
  \begin{subfigure}[t]{0.49\textwidth}
    \includegraphics[width=\textwidth]{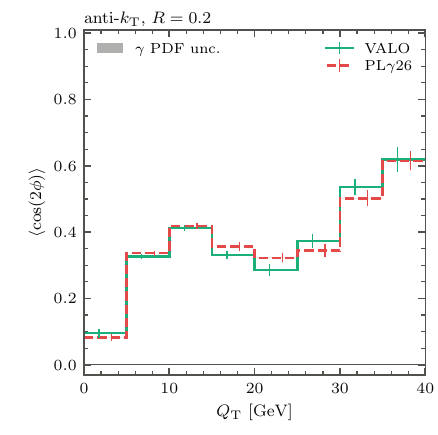}
    \caption{Photon PDFs}\label{fig:cms26-cos2phi-qt-r02-plgamma}
  \end{subfigure}
  \caption{As figures~\ref{fig:cms26-r04-prediction} and~\ref{fig:cms26-r04-parts}, for $\langle\cos(2\phi)\rangle$ with $R=0.2$.}
  \label{fig:cms26-r02}
\end{figure}

\begin{figure}[tbp]
  \centering
  \begin{subfigure}[t]{0.49\textwidth}
    \includegraphics[width=\textwidth]{figures/cms26-qt-compare}
    \caption{LO+PS and NLO+PS}\label{fig:cms26-qt-compare}
  \end{subfigure}\hfill
  \begin{subfigure}[t]{0.49\textwidth}
    \includegraphics[width=\textwidth]{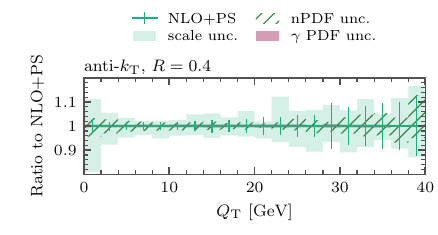}
    \caption{NLO+PS uncertainties}\label{fig:cms26-qt-unc}
  \end{subfigure}\\[1ex]
  \begin{subfigure}[t]{0.49\textwidth}
    \includegraphics[width=\textwidth]{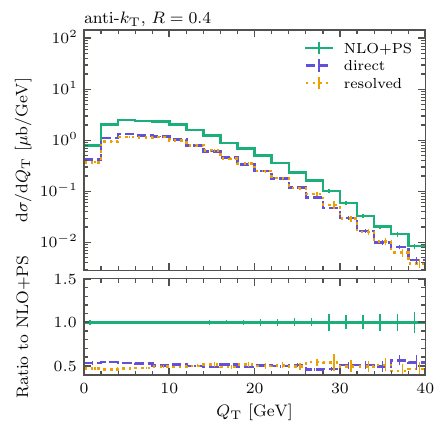}
    \caption{Direct and resolved parts}\label{fig:cms26-qt-split}
  \end{subfigure}\hfill
  \begin{subfigure}[t]{0.49\textwidth}
    \includegraphics[width=\textwidth]{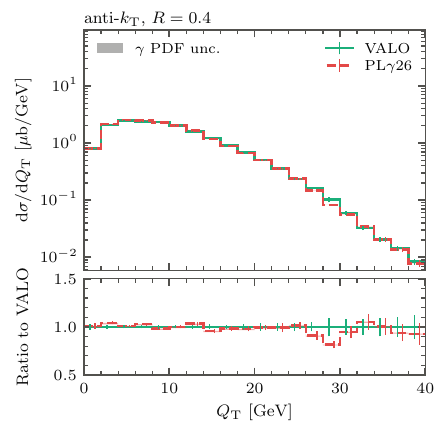}
    \caption{Photon PDFs}\label{fig:cms26-qt-plgamma}
  \end{subfigure}
  \caption{\Sherpa predictions for the cross section differential in $Q_\mathrm{T}$, with $R=0.4$, in the prospective selection. Uncertainties are defined as in figures~\ref{fig:atlas-ym-compare-1} and~\ref{fig:atlas-ym-unc}; panel~(b) shows those of NLO+PS as ratios to its central value. Panel~(c) shows the direct and resolved parts of NLO+PS, which add up to it, and panel~(d) compares the \VALO and \PLgamma photon PDFs, each with its replica band. Lower panels give the ratio to LO+PS in (a), to NLO+PS in (c), and to \VALO in (d). Panel (a) is also shown in figure~\ref{fig:cms26-r04} and is reproduced here for convenience.}
  \label{fig:cms26-qt}
\end{figure}

Figures~\ref{fig:cms26-r04-prediction}--\ref{fig:cms26-qt} give our predictions in the prospective selection. Figure~\ref{fig:cms26-r04-prediction} shows $\langle\cos(2\phi)\rangle$ and $\langle\cos(4\phi)\rangle$ with $R=0.4$ and the uncertainties of NLO+PS, and figure~\ref{fig:cms26-r04-parts} its direct and resolved parts and the comparison of the two photon PDFs. Figure~\ref{fig:cms26-r02} collects the same for $\langle\cos(2\phi)\rangle$ with $R=0.2$, and figure~\ref{fig:cms26-qt} for the $Q_\mathrm{T}$ spectrum with $R=0.4$.

\FloatBarrier

\section{Run cards}
\label{app:runcards}

Listings~\ref{runcard-base}--\ref{runcard-gammapdf} show the \Sherpa run cards used in this study. All settings common to the setups are collected in the base run card of listing~\ref{runcard-base}, which defines the beams, the photon flux and collision geometry of section~\ref{sec:flux}, the parton densities, scales, variations, generation cuts and analyses. Each setup adds a second run card, given after it on the command line, \texttt{Sherpa Base.yaml Sherpa.yaml}, whose settings take precedence over those of the base run card. Listings~\ref{runcard-direct} and~\ref{runcard-resolved} give these for the direct and resolved parts of the NLO+PS dijet prediction. We omit settings of the run control and auxiliary analyses, which have no bearing on the results.

The LO+PS setups follow from removing the NLO-specific settings, i.e.\ \texttt{ME\_\allowbreak GENERATORS}, \texttt{NLO\_\allowbreak SUBTRACTION\_\allowbreak MODE}, \texttt{PSI\_\allowbreak ItMin}, \texttt{NLO\_\allowbreak Mode}, \texttt{NLO\_\allowbreak Order} and the generator choices of each process. For the resolved part with \PLgamma, \texttt{VALO10\_\allowbreak NLO\_\allowbreak MSbar} is replaced with \texttt{PLgamma26\_\allowbreak v1}, including in the photon-PDF variations of listing~\ref{runcard-gammapdf}, and for the predictions with \nCTEQ, \texttt{nNNPDF30\_\allowbreak nlo\_\allowbreak as\_\allowbreak 0118\_\allowbreak A208\_\allowbreak Z82} is replaced with \texttt{nCTEQ15WZSIH\_\allowbreak FullNuc\_\allowbreak 208\_\allowbreak 82}, setting \texttt{SCALE\_\allowbreak VARIATIONS} and \texttt{PDF\_\allowbreak VARIATIONS} to \texttt{None}. Listing~\ref{runcard-d0} gives the run card for the direct part of $\mathrm{D}^0$ production at NLO+PS. In its resolved counterpart the process is \texttt{93 93 -> Q -Q} at \texttt{Order: \{QCD: 2, EW: 0\}} for \texttt{Q} $=4,5$, with \texttt{PLgamma26\_\allowbreak v1} for the photon, as in listing~\ref{runcard-resolved}. Finally, since the PDF variations can be evaluated on the fly for one beam at a time only, the photon-PDF uncertainties are obtained in separate runs of the resolved setups, adding the run card of listing~\ref{runcard-gammapdf}.

\begin{lstlisting}[caption={Base \Sherpa run card, common to all setups.}, label=runcard-base]
EVENT_GENERATION_MODE: W
MI_HANDLER: None

EW_SCHEME: alpha0
YFS: { MODE: off }
ME_QED: { ENABLED: false }

# collider setup
BEAMS: [1000822080, 1000822080]
BEAM_ENERGIES: 2510
BEAM_SPECTRA: [EPA, None]
PDF_LIBRARY: [LHAPDFSherpa]
PDF_SET: [None, nNNPDF30_nlo_as_0118_A208_Z82]
MPI_PDF_SET: [None, nNNPDF30_nlo_as_0118_A208_Z82]

TAGS:
  # explicit (squared) scale variation factors
  FSF: 1.0
  RSF: 1.0
  QSF: 1.0

# photon flux, eq. (*@\eqref{eq:flux}@*), with a Woods-Saxon form factor for 208Pb
EPA:
  Form_Factor: 14
  WoodsSaxon_R: 6.624
  WoodsSaxon_d: 0.549

# survival probability, eq. (*@\eqref{eq:survival}@*), from the optical Glauber model
BEAM_OVERLAP_REJECTION: 2

# transverse position of the struck parton, from the same density
BEAM_TRANSVERSE_PROFILE:
  TYPE: WoodsSaxon
  RMS_RADIUS: 4.509  # transverse rms radius of the same density
  SKIN_DEPTH: 0.549

SCALES: METS{$(FSF)*0.25*H_T2}{$(RSF)*0.25*H_T2}{$(QSF)*0.25*H_T2}

SCALE_VARIATIONS: 4.0*
PDF_VARIATIONS: nNNPDF30_nlo_as_0118_A208_Z82*
PDF_VARIATION_BEAMS: 2

ALPHAS(MZ): 0.118
ORDER_ALPHAS: 2
ALPHAS: {USE_PDF: 0}

SELECTORS:
  - NJetFinder:
      N: 2
      PTMin: 12
      R: 0.6
      Exp: -1
      MassMax: 5.0
  - [HT, 93, 30, E_CMS]

ANALYSIS: Rivet
RIVET:
  USE_HEPMC_SHORT: 1
  --ignore-beams: 1
  --analyses:
    - ATLAS_2024_I2829427
    - CMS_2022_I2075414
\end{lstlisting}

\begin{lstlisting}[caption={\Sherpa run card for the direct part of dijet production at NLO+PS.}, label=runcard-direct]
ME_GENERATORS: [Comix, Amegic, OpenLoops]
NLO_SUBTRACTION_MODE: QCD+QED

PROCESSES:
  - 22 93 -> 93 93:
      Order: {QCD: 1, EW: 1}
      NLO_Mode: MC@NLO
      NLO_Order: {QCD: 1, EW: 0}
      ME_Generator: Amegic
      RS_ME_Generator: Comix
      Loop_Generator: OpenLoops
      Enhance_Function: VAR{H_T2}
\end{lstlisting}

\begin{lstlisting}[caption={\Sherpa run card for the resolved part of dijet production at NLO+PS, with the \VALO photon PDF. The setting \texttt{PSI\_ItMin} is added to improve the results of the warm-up phase of the phase-space optimisation.}, label=runcard-resolved]
ME_GENERATORS: [Comix, Amegic, OpenLoops]

PDF_SET: [VALO10_NLO_MSbar, nNNPDF30_nlo_as_0118_A208_Z82]
MPI_PDF_SET: [VALO10_NLO_MSbar, nNNPDF30_nlo_as_0118_A208_Z82]

PROCESSES:
  - 93 93 -> 93 93:
      PSI_ItMin: 10000
      Order: {QCD: 2, EW: 0}
      NLO_Mode: MC@NLO
      NLO_Order: {QCD: 1, EW: 0}
      ME_Generator: Amegic
      RS_ME_Generator: Comix
      Loop_Generator: OpenLoops
      Enhance_Function: VAR{H_T2}
\end{lstlisting}

\begin{lstlisting}[caption={\Sherpa run card for the direct part of $\mathrm{D}^0$ production at NLO+PS.}, label=runcard-d0]
ME_GENERATORS: [Comix, Amegic, OpenLoops]
NLO_SUBTRACTION_MODE: QCD+QED

# sqrt(s_NN) = 5.36 TeV
BEAM_ENERGIES: 2680

# massive charm and bottom quarks
PARTICLE_DATA:
  4: {Massive: true}
  5: {Massive: true}

# replaces the dijet cuts of the base run card with a selector that never cuts
SELECTORS:
  - [PT, 4, 0, E_CMS]

SCALES: METS{$(FSF)*0.25*H_TM2}{$(RSF)*0.25*H_TM2}{$(QSF)*0.25*H_TM2}

RIVET:
  # keep the full event record, which contains the decayed D0
  USE_HEPMC_SHORT: 0
  --analyses:
    - CMS_2025_I2968597

PROCESSES:
  - 22 93 -> 4 -4:
      Order: {QCD: 1, EW: 1}
      NLO_Mode: MC@NLO
      NLO_Order: {QCD: 1, EW: 0}
      ME_Generator: Amegic
      RS_ME_Generator: Comix
      Loop_Generator: OpenLoops
      Enhance_Function: VAR{H_TM2}
  - 22 93 -> 5 -5:
      Order: {QCD: 1, EW: 1}
      NLO_Mode: MC@NLO
      NLO_Order: {QCD: 1, EW: 0}
      ME_Generator: Amegic
      RS_ME_Generator: Comix
      Loop_Generator: OpenLoops
      Enhance_Function: VAR{H_TM2}
\end{lstlisting}

\begin{lstlisting}[caption={Additional \Sherpa run card for the photon-PDF variations of the resolved part, here for \VALO.}, label=runcard-gammapdf]
SCALE_VARIATIONS: None
PDF_VARIATIONS: VALO10_NLO_MSbar*
PDF_VARIATION_BEAMS: 1
\end{lstlisting}

\bibliographystyle{JHEP}
\bibliography{references}

@article{Loizides:2017ack,
    author = "Loizides, Constantin and Kamin, Jason and d'Enterria, David",
    title = "{Improved Monte Carlo Glauber predictions at present and future nuclear colliders}",
    eprint = "1710.07098",
    archivePrefix = "arXiv",
    primaryClass = "nucl-ex",
    doi = "10.1103/PhysRevC.97.054910",
    journal = "Phys. Rev. C",
    volume = "97",
    number = "5",
    pages = "054910",
    year = "2018",
    note = "[Erratum: Phys.Rev.C 99, 019901 (2019)]"
}

@article{ATLAS:2024mvt,
    author = "Aad, Georges and others",
    collaboration = "ATLAS",
    title = "{Measurement of photonuclear jet production in ultraperipheral Pb+Pb collisions at sNN=5.02{\,}{\,}TeV with the ATLAS detector}",
    eprint = "2409.11060",
    archivePrefix = "arXiv",
    primaryClass = "nucl-ex",
    reportNumber = "CERN-EP-2024-221",
    doi = "10.1103/PhysRevD.111.052006",
    journal = "Phys. Rev. D",
    volume = "111",
    number = "5",
    pages = "052006",
    year = "2025"
}

@article{DeJager:1974liz,
    author = "De Jager, C. W. and De Vries, H. and De Vries, C.",
    title = "{Nuclear charge and magnetization density distribution parameters from elastic electron scattering}",
    doi = "10.1016/S0092-640X(74)80002-1",
    journal = "Atom. Data Nucl. Data Tabl.",
    volume = "14",
    pages = "479--508",
    year = "1974",
    note = "[Erratum: Atom.Data Nucl.Data Tabl. 16, 580--580 (1975)]"
}

@article{Vidovic:1992ik,
    author = "Vidovi{\'c}, M. and Greiner, M. and Best, C. and Soff, G.",
    title = "{Impact parameter dependence of the electromagnetic particle production in ultrarelativistic heavy ion collisions}",
    reportNumber = "GSI-92-52",
    doi = "10.1103/PhysRevC.47.2308",
    journal = "Phys. Rev. C",
    volume = "47",
    pages = "2308--2319",
    year = "1993"
}

@article{Budnev:1975poe,
    author = "Budnev, V. M. and Ginzburg, I. F. and Meledin, G. V. and Serbo, V. G.",
    title = "{The Two photon particle production mechanism. Physical problems. Applications. Equivalent photon approximation}",
    doi = "10.1016/0370-1573(75)90009-5",
    journal = "Phys. Rept.",
    volume = "15",
    pages = "181--281",
    year = "1975"
}

@article{CMS:2022lbi,
    author = "Tumasyan, Armen and others",
    collaboration = "CMS",
    title = "{Azimuthal Correlations within Exclusive Dijets with Large Momentum Transfer in Photon-Lead Collisions}",
    eprint = "2205.00045",
    archivePrefix = "arXiv",
    primaryClass = "nucl-ex",
    reportNumber = "CMS-HIN-18-011, CERN-EP-2021-071",
    doi = "10.1103/PhysRevLett.131.051901",
    journal = "Phys. Rev. Lett.",
    volume = "131",
    number = "5",
    pages = "051901",
    year = "2023"
}

@article{CMS:2025jjx,
    author = "Chekhovsky, Vladimir and others",
    collaboration = "CMS",
    title = "{Measurement of D0 Meson Photoproduction in Ultraperipheral Heavy Ion Collisions}",
    eprint = "2509.08626",
    archivePrefix = "arXiv",
    primaryClass = "nucl-ex",
    reportNumber = "CMS-HIN-24-003, CERN-EP-2025-095",
    doi = "10.1103/lckg-sdh9",
    journal = "Phys. Rev. Lett.",
    volume = "136",
    number = "12",
    pages = "122303",
    year = "2026"
}

@article{Cacciari:2025tgr,
    author = "Cacciari, Matteo and Innocenti, Gian Michele and Sta{\'s}to, Anna M.",
    title = "{Inclusive open charm photoproduction in ultraperipheral collisions at the LHC with in the generalized photon-nucleus fixed-order next-to-leading logarithm framework}",
    eprint = "2506.09893",
    archivePrefix = "arXiv",
    primaryClass = "hep-ph",
    doi = "10.1103/1w13-r2tr",
    journal = "Phys. Rev. D",
    volume = "112",
    number = "9",
    pages = "094029",
    year = "2025"
}

@article{Krauss:2026dnq,
    author = "Krauss, Frank and Meinzinger, Peter",
    title = "{Automated higher-order predictions for ultra-peripheral collisions with full impact-parameter dependence}",
    eprint = "2607.18834",
    archivePrefix = "arXiv",
    primaryClass = "hep-ph",
    reportNumber = "ZU-TH 26/26, IPPP/26/57",
    month = "7",
    year = "2026"
}

@article{Sherpa:2024mfk,
    author = "Bothmann, Enrico and others",
    collaboration = "Sherpa",
    title = "{Event generation with Sherpa 3}",
    eprint = "2410.22148",
    archivePrefix = "arXiv",
    primaryClass = "hep-ph",
    reportNumber = "IPPP/24/67, LTH-1385, FERMILAB-PUB-24-0748-T, ZU-TH 51/24, MCNET-24-17, CERN-TH-2024-171",
    doi = "10.1007/JHEP12(2024)156",
    journal = "JHEP",
    volume = "12",
    pages = "156",
    year = "2024"
}

@article{Buckley:2014ana,
    author = {Buckley, Andy and Ferrando, James and Lloyd, Stephen and Nordstr{\"o}m, Karl and Page, Ben and R{\"u}fenacht, Martin and Sch{\"o}nherr, Marek and Watt, Graeme},
    title = "{LHAPDF6: parton density access in the LHC precision era}",
    eprint = "1412.7420",
    archivePrefix = "arXiv",
    primaryClass = "hep-ph",
    reportNumber = "GLAS-PPE-2014-05, MCNET-14-29, IPPP-14-111, DCPT-14-222",
    doi = "10.1140/epjc/s10052-015-3318-8",
    journal = "Eur. Phys. J. C",
    volume = "75",
    pages = "132",
    year = "2015"
}

@article{Schumann:2007mg,
    author = "Schumann, Steffen and Krauss, Frank",
    title = "{A Parton shower algorithm based on Catani-Seymour dipole factorisation}",
    eprint = "0709.1027",
    archivePrefix = "arXiv",
    primaryClass = "hep-ph",
    reportNumber = "DCPT-07-86, IPPP-07-43",
    doi = "10.1088/1126-6708/2008/03/038",
    journal = "JHEP",
    volume = "03",
    pages = "038",
    year = "2008"
}

@article{Krauss:2001iv,
    author = "Krauss, F. and Kuhn, R. and Soff, G.",
    title = "{AMEGIC++ 1.0: A Matrix element generator in C++}",
    eprint = "hep-ph/0109036",
    archivePrefix = "arXiv",
    reportNumber = "CAVENDISH-HEP-01-11",
    doi = "10.1088/1126-6708/2002/02/044",
    journal = "JHEP",
    volume = "02",
    pages = "044",
    year = "2002"
}

@article{Gleisberg:2008fv,
    author = "Gleisberg, Tanju and H{\"o}che, Stefan",
    title = "{Comix, a new matrix element generator}",
    eprint = "0808.3674",
    archivePrefix = "arXiv",
    primaryClass = "hep-ph",
    reportNumber = "SLAC-PUB-13232, IPPP-08-31, DCPT-08-62, MCNET-08-08",
    doi = "10.1088/1126-6708/2008/12/039",
    journal = "JHEP",
    volume = "12",
    pages = "039",
    year = "2008"
}

@article{Cascioli:2011va,
    author = "Cascioli, Fabio and Maierhofer, Philipp and Pozzorini, Stefano",
    title = "{Scattering Amplitudes with Open Loops}",
    eprint = "1111.5206",
    archivePrefix = "arXiv",
    primaryClass = "hep-ph",
    reportNumber = "ZU-TH-23-11, LPN11-66",
    doi = "10.1103/PhysRevLett.108.111601",
    journal = "Phys. Rev. Lett.",
    volume = "108",
    pages = "111601",
    year = "2012"
}

@article{Hoeche:2011fd,
    author = "H{\"o}che, Stefan and Krauss, Frank and Sch{\"o}nherr, Marek and Siegert, Frank",
    title = "{A critical appraisal of NLO+PS matching methods}",
    eprint = "1111.1220",
    archivePrefix = "arXiv",
    primaryClass = "hep-ph",
    reportNumber = "SLAC-PUB-14661, IPPP-11-67, DCPT-11-134, LPN11-58, FR-PHENO-2011-019, MCNET-11-24",
    doi = "10.1007/JHEP09(2012)049",
    journal = "JHEP",
    volume = "09",
    pages = "049",
    year = "2012"
}

@article{Gleisberg:2007md,
    author = "Gleisberg, Tanju and Krauss, Frank",
    title = "{Automating dipole subtraction for QCD NLO calculations}",
    eprint = "0709.2881",
    archivePrefix = "arXiv",
    primaryClass = "hep-ph",
    reportNumber = "DCPT-07-88, IPPP-07-44",
    doi = "10.1140/epjc/s10052-007-0495-0",
    journal = "Eur. Phys. J. C",
    volume = "53",
    pages = "501--523",
    year = "2008"
}

@article{Chahal:2022rid,
    author = "Chahal, Gurpreet Singh and Krauss, Frank",
    title = "{Cluster Hadronisation in Sherpa}",
    eprint = "2203.11385",
    archivePrefix = "arXiv",
    primaryClass = "hep-ph",
    reportNumber = "IPPP/22/14",
    doi = "10.21468/SciPostPhys.13.2.019",
    journal = "SciPost Phys.",
    volume = "13",
    number = "2",
    pages = "019",
    year = "2022"
}

@article{Bothmann:2016nao,
    author = {Bothmann, Enrico and Sch{\"o}nherr, Marek and Schumann, Steffen},
    title = "{Reweighting QCD matrix-element and parton-shower calculations}",
    eprint = "1606.08753",
    archivePrefix = "arXiv",
    primaryClass = "hep-ph",
    reportNumber = "MCNET-16-22, ZU-TH-21-16, ZU--TH--21-16",
    doi = "10.1140/epjc/s10052-016-4430-0",
    journal = "Eur. Phys. J. C",
    volume = "76",
    number = "11",
    pages = "590",
    year = "2016"
}

@article{Buckley:2019xhk,
    author = {Buckley, Andy and Ilten, Philip and Konstantinov, Dmitri and L{\"o}nnblad, Leif and Monk, James and Pokorski, Witold and Przedzinski, Tomasz and Verbytskyi, Andrii},
    title = "{The HepMC3 event record library for Monte Carlo event generators}",
    eprint = "1912.08005",
    archivePrefix = "arXiv",
    primaryClass = "hep-ph",
    reportNumber = "MPP-2019-258, MCNET-19-27, LU-TP 19-58",
    doi = "10.1016/j.cpc.2020.107310",
    journal = "Comput. Phys. Commun.",
    volume = "260",
    pages = "107310",
    year = "2021"
}

@article{Bierlich:2019rhm,
    author = "Bierlich, Christian and others",
    title = "{Robust Independent Validation of Experiment and Theory: Rivet version 3}",
    eprint = "1912.05451",
    archivePrefix = "arXiv",
    primaryClass = "hep-ph",
    reportNumber = "MCnet-19-26",
    doi = "10.21468/SciPostPhys.8.2.026",
    journal = "SciPost Phys.",
    volume = "8",
    pages = "026",
    year = "2020"
}

@article{AbdulKhalek:2022fyi,
    author = "Abdul Khalek, Rabah and Gauld, Rhorry and Giani, Tommaso and Nocera, Emanuele R. and Rabemananjara, Tanjona R. and Rojo, Juan",
    title = "{nNNPDF3.0: evidence for a modified partonic structure in heavy nuclei}",
    eprint = "2201.12363",
    archivePrefix = "arXiv",
    primaryClass = "hep-ph",
    reportNumber = "Nikhef-2021-028, BONN-TH-2021-14",
    doi = "10.1140/epjc/s10052-022-10417-7",
    journal = "Eur. Phys. J. C",
    volume = "82",
    number = "6",
    pages = "507",
    year = "2022"
}

@article{Duwentaster:2021ioo,
    author = {Duwent{\"a}ster, P. and Husov{\'a}, L. A. and Je{\v{z}}o, T. and Klasen, M. and Kova{\v{r}}{\'\i}k, K. and Kusina, A. and Muzakka, K. F. and Olness, F. I. and Schienbein, I. and Yu, J. Y.},
    title = "{Impact of inclusive hadron production data on nuclear gluon PDFs}",
    eprint = "2105.09873",
    archivePrefix = "arXiv",
    primaryClass = "hep-ph",
    reportNumber = "KA-TP-10-2021, MS-TP-21-11, P3H-21-033,
  SMU-HEP-21-05,IFJPAN-IV-2021-9",
    doi = "10.1103/PhysRevD.104.094005",
    journal = "Phys. Rev. D",
    volume = "104",
    pages = "094005",
    year = "2021"
}

@article{Frixione:2002ik,
    author = "Frixione, Stefano and Webber, Bryan R.",
    title = "{Matching NLO QCD computations and parton shower simulations}",
    eprint = "hep-ph/0204244",
    archivePrefix = "arXiv",
    reportNumber = "CAVENDISH-HEP-02-01, LAPTH-905-02, GEF-TH-2-2002",
    doi = "10.1088/1126-6708/2002/06/029",
    journal = "JHEP",
    volume = "06",
    pages = "029",
    year = "2002"
}

@article{Schonherr:2017qcj,
    author = {Sch{\"o}nherr, Marek},
    title = "{An automated subtraction of NLO EW infrared divergences}",
    eprint = "1712.07975",
    archivePrefix = "arXiv",
    primaryClass = "hep-ph",
    reportNumber = "CERN-TH-17-281, CERN-TH-2017-281, MCNET-17-24",
    doi = "10.1140/epjc/s10052-018-5600-z",
    journal = "Eur. Phys. J. C",
    volume = "78",
    number = "2",
    pages = "119",
    year = "2018"
}

@article{Buccioni:2019sur,
    author = {Buccioni, Federico and Lang, Jean-Nicolas and Lindert, Jonas M. and Maierh{\"o}fer, Philipp and Pozzorini, Stefano and Zhang, Hantian and Zoller, Max F.},
    title = "{OpenLoops 2}",
    eprint = "1907.13071",
    archivePrefix = "arXiv",
    primaryClass = "hep-ph",
    reportNumber = "IPPP/19/62, FR-PHENO-2019-12, PSI-PR-19-15, ZU-TH 37/19",
    doi = "10.1140/epjc/s10052-019-7306-2",
    journal = "Eur. Phys. J. C",
    volume = "79",
    number = "10",
    pages = "866",
    year = "2019"
}

@article{Denner:2016kdg,
    author = "Denner, Ansgar and Dittmaier, Stefan and Hofer, Lars",
    title = "{COLLIER: a fortran-based Complex One-Loop LIbrary in Extended Regularizations}",
    eprint = "1604.06792",
    archivePrefix = "arXiv",
    primaryClass = "hep-ph",
    reportNumber = "FR-PHENO-2016-003, ICCUB-16-016",
    doi = "10.1016/j.cpc.2016.10.013",
    journal = "Comput. Phys. Commun.",
    volume = "212",
    pages = "220--238",
    year = "2017"
}

@article{Ossola:2007ax,
    author = "Ossola, Giovanni and Papadopoulos, Costas G. and Pittau, Roberto",
    title = "{CutTools: A Program implementing the OPP reduction method to compute one-loop amplitudes}",
    eprint = "0711.3596",
    archivePrefix = "arXiv",
    primaryClass = "hep-ph",
    doi = "10.1088/1126-6708/2008/03/042",
    journal = "JHEP",
    volume = "03",
    pages = "042",
    year = "2008"
}

@article{vanHameren:2010cp,
    author = "van Hameren, A.",
    title = "{OneLOop: For the evaluation of one-loop scalar functions}",
    eprint = "1007.4716",
    archivePrefix = "arXiv",
    primaryClass = "hep-ph",
    reportNumber = "IFJPAN-IV-2010-7",
    doi = "10.1016/j.cpc.2011.06.011",
    journal = "Comput. Phys. Commun.",
    volume = "182",
    pages = "2427--2438",
    year = "2011"
}

@article{Buccioni:2017yxi,
    author = "Buccioni, Federico and Pozzorini, Stefano and Zoller, Max",
    title = "{On-the-fly reduction of open loops}",
    eprint = "1710.11452",
    archivePrefix = "arXiv",
    primaryClass = "hep-ph",
    reportNumber = "ZU-TH-29-17",
    doi = "10.1140/epjc/s10052-018-5562-1",
    journal = "Eur. Phys. J. C",
    volume = "78",
    number = "1",
    pages = "70",
    year = "2018"
}

@article{Chithirasreemadam:2026mqp,
    author = "Chithirasreemadam, Madhav and Guzey, Vadim and Hekhorn, Felix and Helenius, Ilkka and Paukkunen, Hannu",
    title = "{VALO1.0: New real-photon parton distributions with Monte Carlo uncertainties}",
    eprint = "2606.07189",
    archivePrefix = "arXiv",
    primaryClass = "hep-ph",
    month = "6",
    year = "2026"
}

@article{Buckley:2026tbf,
    author = "Buckley, Andy and Krauss, Frank and Meinzinger, Peter and Narendran, Vithyaban Anjelo",
    title = "{Particle-level parton densities and uncertainties for the resolved photon at NLO}",
    eprint = "2610.31224",
    archivePrefix = "arXiv",
    primaryClass = "hep-ph",
    reportNumber = "IPPP/26/77, MCnet-26-34, ZU-TH 43/26",
    month = "10",
    year = "2026"
}

@article{Bertulani:1987tz,
    author = "Bertulani, Carlos A. and Baur, Gerhard",
    title = "{Electromagnetic Processes in Relativistic Heavy Ion Collisions}",
    reportNumber = "JUL-2163",
    doi = "10.1016/0370-1573(88)90142-1",
    journal = "Phys. Rept.",
    volume = "163",
    pages = "299",
    year = "1988"
}

@article{Krauss:1997vr,
    author = "Krauss, F. and Greiner, M. and Soff, G.",
    title = "{Photon and gluon induced processes in relativistic heavy ion collisions}",
    doi = "10.1016/S0146-6410(97)00049-5",
    journal = "Prog. Part. Nucl. Phys.",
    volume = "39",
    pages = "503--564",
    year = "1997"
}

@article{Baur:2001jj,
    author = "Baur, Gerhard and Hencken, Kai and Trautmann, Dirk and Sadovsky, Serguei and Kharlov, Yuri",
    title = "{Coherent gamma gamma and gamma-A interactions in very peripheral collisions at relativistic ion colliders}",
    eprint = "hep-ph/0112211",
    archivePrefix = "arXiv",
    doi = "10.1016/S0370-1573(01)00101-6",
    journal = "Phys. Rept.",
    volume = "364",
    pages = "359--450",
    year = "2002"
}

@article{Bertulani:2005ru,
    author = "Bertulani, Carlos A. and Klein, Spencer R. and Nystrand, Joakim",
    title = "{Physics of ultra-peripheral nuclear collisions}",
    eprint = "nucl-ex/0502005",
    archivePrefix = "arXiv",
    doi = "10.1146/annurev.nucl.55.090704.151526",
    journal = "Ann. Rev. Nucl. Part. Sci.",
    volume = "55",
    pages = "271--310",
    year = "2005"
}

@article{Baltz:2007kq,
    author = "Baltz, A. J. and others",
    title = "{The Physics of Ultraperipheral Collisions at the LHC}",
    eprint = "0706.3356",
    archivePrefix = "arXiv",
    primaryClass = "nucl-ex",
    doi = "10.1016/j.physrep.2007.12.001",
    journal = "Phys. Rept.",
    volume = "458",
    pages = "1--171",
    year = "2008"
}

@article{Klein:2020fmr,
    author = "Klein, Spencer and Steinberg, Peter",
    title = "{Photonuclear and Two-photon Interactions at High-Energy Nuclear Colliders}",
    eprint = "2005.01872",
    archivePrefix = "arXiv",
    primaryClass = "nucl-ex",
    doi = "10.1146/annurev-nucl-030320-033923",
    journal = "Ann. Rev. Nucl. Part. Sci.",
    volume = "70",
    pages = "323--354",
    year = "2020"
}

@article{Contreras:2026aqv,
    author = "Contreras, Jes{\'u}s Guillermo and Klein, Spencer Robert",
    title = "{Ultra-peripheral Collisions}",
    eprint = "2607.18535",
    archivePrefix = "arXiv",
    primaryClass = "hep-ex",
    month = "7",
    year = "2026"
}

@article{Fermi:1924tc,
    author = "Fermi, E.",
    title = "{On the Theory of the impact between atoms and electrically charged particles}",
    doi = "10.1007/BF03184853",
    journal = "Z. Phys.",
    volume = "29",
    pages = "315--327",
    year = "1924"
}

@article{vonWeizsacker:1934nji,
    author = "von Weizs{\"a}cker, C. F.",
    title = "{Radiation emitted in collisions of very fast electrons}",
    doi = "10.1007/BF01333110",
    journal = "Z. Phys.",
    volume = "88",
    pages = "612--625",
    year = "1934"
}

@article{Williams:1934ad,
    author = "Williams, E. J.",
    title = "{Nature of the high-energy particles of penetrating radiation and status of ionization and radiation formulae}",
    doi = "10.1103/PhysRev.45.729",
    journal = "Phys. Rev.",
    volume = "45",
    pages = "729--730",
    year = "1934"
}

@article{Klasen:2002xb,
    author = "Klasen, Michael",
    title = "{Theory of hard photoproduction}",
    eprint = "hep-ph/0206169",
    archivePrefix = "arXiv",
    reportNumber = "DESY-02-086",
    doi = "10.1103/RevModPhys.74.1221",
    journal = "Rev. Mod. Phys.",
    volume = "74",
    pages = "1221--1282",
    year = "2002"
}

@article{Nisius:1999cv,
    author = "Nisius, Richard",
    title = "{The Photon structure from deep inelastic electron photon scattering}",
    eprint = "hep-ex/9912049",
    archivePrefix = "arXiv",
    doi = "10.1016/S0370-1573(99)00115-5",
    journal = "Phys. Rept.",
    volume = "332",
    pages = "165--317",
    year = "2000"
}

@article{ATLAS:2017sfe,
    author = "Aaboud, Morad and others",
    collaboration = "ATLAS",
    title = "{Measurement of the exclusive $\gamma \gamma \rightarrow \mu^+ \mu^-$ process in proton-proton collisions at $\sqrt{s}=13$ TeV with the ATLAS detector}",
    eprint = "1708.04053",
    archivePrefix = "arXiv",
    primaryClass = "hep-ex",
    reportNumber = "CERN-EP-2017-151",
    doi = "10.1016/j.physletb.2017.12.043",
    journal = "Phys. Lett. B",
    volume = "777",
    pages = "303--323",
    year = "2018"
}

@article{ATLAS:2020epq,
    author = "Aad, Georges and others",
    collaboration = "ATLAS",
    title = "{Exclusive dimuon production in ultraperipheral Pb+Pb collisions at $\sqrt{s_{\mathrm{NN}}} = 5.02$ TeV with ATLAS}",
    eprint = "2011.12211",
    archivePrefix = "arXiv",
    primaryClass = "nucl-ex",
    reportNumber = "CERN-EP-2020-138",
    doi = "10.1103/PhysRevC.104.024906",
    journal = "Phys. Rev. C",
    volume = "104",
    pages = "024906",
    year = "2021"
}

@article{ATLAS:2022srr,
    author = "Aad, Georges and others",
    collaboration = "ATLAS",
    title = "{Exclusive dielectron production in ultraperipheral Pb+Pb collisions at $ \sqrt{s_{\textrm{NN}}} $ = 5.02 TeV with ATLAS}",
    eprint = "2207.12781",
    archivePrefix = "arXiv",
    primaryClass = "nucl-ex",
    reportNumber = "CERN-EP-2022-130",
    doi = "10.1007/JHEP06(2023)182",
    journal = "JHEP",
    volume = "2306",
    pages = "182",
    year = "2023"
}

@article{CMS:2020skx,
    author = "Sirunyan, Albert M and others",
    collaboration = "CMS",
    title = "{Observation of Forward Neutron Multiplicity Dependence of Dimuon Acoplanarity in Ultraperipheral Pb-Pb Collisions at $\sqrt{s_{NN}}$=5.02{\,}{\,}TeV}",
    eprint = "2011.05239",
    archivePrefix = "arXiv",
    primaryClass = "hep-ex",
    reportNumber = "CMS-HIN-19-014, CERN-EP-2020-196",
    doi = "10.1103/PhysRevLett.127.122001",
    journal = "Phys. Rev. Lett.",
    volume = "127",
    number = "12",
    pages = "122001",
    year = "2021"
}

@article{ATLAS:2022ryk,
    author = "Aad, Georges and others",
    collaboration = "ATLAS",
    title = "{Observation of the {\ensuremath{\gamma}}{\ensuremath{\gamma}}{\textrightarrow}{\ensuremath{\tau}}{\ensuremath{\tau}} Process in Pb+Pb Collisions and Constraints on the {\ensuremath{\tau}}-Lepton Anomalous Magnetic Moment with the ATLAS Detector}",
    eprint = "2204.13478",
    archivePrefix = "arXiv",
    primaryClass = "hep-ex",
    reportNumber = "CERN-EP-2022-079",
    doi = "10.1103/PhysRevLett.131.151802",
    journal = "Phys. Rev. Lett.",
    volume = "131",
    number = "15",
    pages = "151802",
    year = "2023"
}

@article{CMS:2022arf,
    author = "Tumasyan, Armen and others",
    collaboration = "CMS",
    title = "{Observation of $\tau$ lepton pair production in ultraperipheral lead-lead collisions at $\sqrt{s_\mathrm{NN}}$ = 5.02 TeV}",
    eprint = "2206.05192",
    archivePrefix = "arXiv",
    primaryClass = "nucl-ex",
    reportNumber = "CMS-HIN-21-009, CERN-EP-2022-098",
    doi = "10.1103/PhysRevLett.131.151803",
    journal = "Phys. Rev. Lett.",
    volume = "131",
    pages = "151803",
    year = "2023"
}

@article{CMS:2024qjo,
    author = "Hayrapetyan, Aram and others",
    collaboration = "CMS",
    title = "{Observation of $\gamma\gamma\to\tau\tau$ in proton-proton collisions and limits on the anomalous electromagnetic moments of the $\tau$ lepton}",
    eprint = "2406.03975",
    archivePrefix = "arXiv",
    primaryClass = "hep-ex",
    reportNumber = "CMS-SMP-23-005, CERN-EP-2024-127",
    doi = "10.1088/1361-6633/ad6fcb",
    journal = "Rept. Prog. Phys.",
    volume = "87",
    number = "10",
    pages = "107801",
    year = "2024"
}

@article{ATLAS:2026wrz,
    author = "Aad, Georges and others",
    collaboration = "ATLAS",
    title = "{Differential measurements of {\ensuremath{\gamma}}{\ensuremath{\gamma}} {\textrightarrow} {\ensuremath{\tau}}{\ensuremath{\tau}} and constraints on {\ensuremath{\tau}}-lepton electromagnetic moments in Pb+Pb collisions at $ \sqrt{s_{\mathrm{NN}}}=5.02 $ TeV with ATLAS}",
    eprint = "2605.04584",
    archivePrefix = "arXiv",
    primaryClass = "nucl-ex",
    reportNumber = "CERN-EP-2026-135",
    doi = "10.1007/JHEP10(2026)053",
    journal = "JHEP",
    volume = "10",
    pages = "053",
    year = "2026"
}

@article{ATLAS:2017fur,
    author = "Aaboud, Morad and others",
    collaboration = "ATLAS",
    title = "{Evidence for light-by-light scattering in heavy-ion collisions with the ATLAS detector at the LHC}",
    eprint = "1702.01625",
    archivePrefix = "arXiv",
    primaryClass = "hep-ex",
    reportNumber = "CERN-EP-2016-316",
    doi = "10.1038/nphys4208",
    journal = "Nature Phys.",
    volume = "13",
    number = "9",
    pages = "852--858",
    year = "2017"
}

@article{CMS:2018erd,
    author = "Sirunyan, Albert M and others",
    collaboration = "CMS",
    title = "{Evidence for light-by-light scattering and searches for axion-like particles in ultraperipheral PbPb collisions at $\sqrt{s_\mathrm{NN}} =$ 5.02 TeV}",
    eprint = "1810.04602",
    archivePrefix = "arXiv",
    primaryClass = "hep-ex",
    reportNumber = "CMS-FSQ-16-012, CERN-EP-2018-271",
    doi = "10.1016/j.physletb.2019.134826",
    journal = "Phys. Lett. B",
    volume = "797",
    pages = "134826",
    year = "2019"
}

@article{ATLAS:2019azn,
    author = "Aad, Georges and others",
    collaboration = "ATLAS",
    title = "{Observation of light-by-light scattering in ultraperipheral Pb+Pb collisions with the ATLAS detector}",
    eprint = "1904.03536",
    archivePrefix = "arXiv",
    primaryClass = "hep-ex",
    reportNumber = "CERN-EP-2019-051",
    doi = "10.1103/PhysRevLett.123.052001",
    journal = "Phys. Rev. Lett.",
    volume = "123",
    number = "5",
    pages = "052001",
    year = "2019"
}

@article{ATLAS:2020hii,
    author = "Aad, Georges and others",
    collaboration = "ATLAS",
    title = "{Measurement of light-by-light scattering and search for axion-like particles with 2.2 nb$^{-1}$ of Pb+Pb data with the ATLAS detector}",
    eprint = "2008.05355",
    archivePrefix = "arXiv",
    primaryClass = "hep-ex",
    reportNumber = "CERN-EP-2020-135",
    doi = "10.1007/JHEP03(2021)243",
    journal = "JHEP",
    volume = "03",
    pages = "243",
    year = "2021",
    note = "[Erratum: JHEP 11, 050 (2021)]"
}

@article{CMS:2016rtz,
    author = "Khachatryan, Vardan and others",
    collaboration = "CMS",
    title = "{Evidence for exclusive $\gamma\gamma \to W^+ W^-$ production and constraints on anomalous quartic gauge couplings in $pp$ collisions at $ \sqrt{s}=7 $ and 8 TeV}",
    eprint = "1604.04464",
    archivePrefix = "arXiv",
    primaryClass = "hep-ex",
    reportNumber = "CMS-FSQ-13-008, CERN-EP-2016-073",
    doi = "10.1007/JHEP08(2016)119",
    journal = "JHEP",
    volume = "08",
    pages = "119",
    year = "2016"
}

@article{ATLAS:2016lse,
    author = "Aaboud, Morad and others",
    collaboration = "ATLAS",
    title = "{Measurement of exclusive $\gamma\gamma\rightarrow W^+W^-$ production and search for exclusive Higgs boson production in $pp$ collisions at $\sqrt{s} = 8$ TeV using the ATLAS detector}",
    eprint = "1607.03745",
    archivePrefix = "arXiv",
    primaryClass = "hep-ex",
    reportNumber = "CERN-EP-2016-123",
    doi = "10.1103/PhysRevD.94.032011",
    journal = "Phys. Rev. D",
    volume = "94",
    number = "3",
    pages = "032011",
    year = "2016"
}

@article{ATLAS:2020iwi,
    author = "Aad, Georges and others",
    collaboration = "ATLAS",
    title = "{Observation of photon-induced $W^+W^-$ production in $pp$ collisions at $\sqrt{s}=13$ TeV using the ATLAS detector}",
    eprint = "2010.04019",
    archivePrefix = "arXiv",
    primaryClass = "hep-ex",
    reportNumber = "CERN-EP-2020-165",
    doi = "10.1016/j.physletb.2021.136190",
    journal = "Phys. Lett. B",
    volume = "816",
    pages = "136190",
    year = "2021"
}

@article{CMS:2022dmc,
    author = "Tumasyan, Armen and others",
    collaboration = "CMS, TOTEM",
    title = "{Search for high-mass exclusive $\gamma\gamma\to WW$ and $\gamma\gamma\to ZZ$ production in proton-proton collisions at $\sqrt{s}$ = 13 TeV}",
    eprint = "2211.16320",
    archivePrefix = "arXiv",
    primaryClass = "hep-ex",
    reportNumber = "CMS-SMP-21-014, TOTEM-2022-002, CERN-EP-2022-177",
    doi = "10.1007/JHEP07(2023)229",
    journal = "JHEP",
    volume = "07",
    pages = "229",
    year = "2023"
}

@article{ALICE:2012yye,
    author = "Abelev, Betty and others",
    collaboration = "ALICE",
    title = "{Coherent $J/\psi$ photoproduction in ultra-peripheral Pb-Pb collisions at $\sqrt{s_{NN}} = 2.76$ TeV}",
    eprint = "1209.3715",
    archivePrefix = "arXiv",
    primaryClass = "nucl-ex",
    reportNumber = "CERN-PH-EP-2012-270",
    doi = "10.1016/j.physletb.2012.11.059",
    journal = "Phys. Lett. B",
    volume = "718",
    pages = "1273--1283",
    year = "2013"
}

@article{ALICE:2019tqa,
    author = "Acharya, Shreyasi and others",
    collaboration = "ALICE",
    title = "{Coherent J/$\psi$ photoproduction at forward rapidity in ultra-peripheral Pb-Pb collisions at $\sqrt{s_{\rm{NN}}}=5.02$ TeV}",
    eprint = "1904.06272",
    archivePrefix = "arXiv",
    primaryClass = "nucl-ex",
    reportNumber = "CERN-EP-2019-069",
    doi = "10.1016/j.physletb.2019.134926",
    journal = "Phys. Lett. B",
    volume = "798",
    pages = "134926",
    year = "2019"
}

@article{ALICE:2020ugp,
    author = "Acharya, Shreyasi and others",
    collaboration = "ALICE",
    title = "{Coherent photoproduction of $\rho^{0}$ vector mesons in ultra-peripheral Pb-Pb collisions at $ \sqrt{{\mathrm{s}}_{\mathrm{NN}}} $ = 5.02 TeV}",
    eprint = "2002.10897",
    archivePrefix = "arXiv",
    primaryClass = "nucl-ex",
    reportNumber = "CERN-EP-2020-021",
    doi = "10.1007/JHEP06(2020)035",
    journal = "JHEP",
    volume = "06",
    pages = "035",
    year = "2020"
}

@article{ALICE:2021gpt,
    author = "Acharya, Shreyasi and others",
    collaboration = "ALICE",
    title = "{Coherent $J/\psi$ and $\psi'$ photoproduction at midrapidity in ultra-peripheral Pb-Pb collisions at $\sqrt{s_{\mathrm{NN}}}~=~5.02$ TeV}",
    eprint = "2101.04577",
    archivePrefix = "arXiv",
    primaryClass = "nucl-ex",
    reportNumber = "CERN-EP-2021-002",
    doi = "10.1140/epjc/s10052-021-09437-6",
    journal = "Eur. Phys. J. C",
    volume = "81",
    number = "8",
    pages = "712",
    year = "2021"
}

@article{CMS:2023snh,
    author = "Tumasyan, Armen and others",
    collaboration = "CMS",
    title = "{Probing Small Bjorken-x Nuclear Gluonic Structure via Coherent J/{\ensuremath{\psi}} Photoproduction in Ultraperipheral Pb-Pb Collisions at sNN=5.02{\,}{\,}TeV}",
    eprint = "2303.16984",
    archivePrefix = "arXiv",
    primaryClass = "nucl-ex",
    reportNumber = "CMS-HIN-22-002, CERN-EP-2023-031",
    doi = "10.1103/PhysRevLett.131.262301",
    journal = "Phys. Rev. Lett.",
    volume = "131",
    number = "26",
    pages = "262301",
    year = "2023"
}

@article{LHCb:2022ahs,
    author = "Aaij, R. and others",
    collaboration = "LHCb",
    title = "{Study of exclusive photoproduction of charmonium in ultra-peripheral lead-lead collisions}",
    eprint = "2206.08221",
    archivePrefix = "arXiv",
    primaryClass = "hep-ex",
    reportNumber = "LHCb-PAPER-2022-012, CERN-EP-2022-108",
    doi = "10.1007/JHEP06(2023)146",
    journal = "JHEP",
    volume = "06",
    pages = "146",
    year = "2023"
}

@article{ATLAS:2025aav,
    author = "Aad, Georges and others",
    collaboration = "ATLAS",
    title = "{Measurement of coherent exclusive J/{\ensuremath{\psi}} {\textrightarrow} {\ensuremath{\mu}}$^{+}${\ensuremath{\mu}}$^{-}$ production in ultraperipheral Pb+Pb collisions at $ \sqrt{s_{\textrm{NN}}}=5.36 $ TeV with the ATLAS detector}",
    eprint = "2509.04135",
    archivePrefix = "arXiv",
    primaryClass = "nucl-ex",
    reportNumber = "CERN-EP-2025-180",
    doi = "10.1007/JHEP04(2026)020",
    journal = "JHEP",
    volume = "04",
    pages = "020",
    year = "2026"
}

@article{ATLAS:2021jhn,
    author = "Aad, Georges and others",
    collaboration = "ATLAS",
    title = "{Two-particle azimuthal correlations in photonuclear ultraperipheral Pb+Pb collisions at 5.02 TeV with ATLAS}",
    eprint = "2101.10771",
    archivePrefix = "arXiv",
    primaryClass = "nucl-ex",
    reportNumber = "CERN-EP-2020-246",
    doi = "10.1103/PhysRevC.104.014903",
    journal = "Phys. Rev. C",
    volume = "104",
    number = "1",
    pages = "014903",
    year = "2021"
}

@article{ATLAS:2025tof,
    author = "Aad, Georges and others",
    collaboration = "ATLAS",
    title = "{Charged-hadron and identified-hadron (KS0,~{\ensuremath{\Lambda}},~{\ensuremath{\Xi}}{\ensuremath{-}}) yield measurements in photonuclear Pb+Pb and p+Pb collisions at sNN=5.02TeV with ATLAS}",
    eprint = "2503.08181",
    archivePrefix = "arXiv",
    primaryClass = "nucl-ex",
    reportNumber = "CERN-EP-2025-040",
    doi = "10.1103/7lx4-x8rw",
    journal = "Phys. Rev. C",
    volume = "111",
    number = "6",
    pages = "064908",
    year = "2025"
}

@article{CMS:2022doq,
    author = "Tumasyan, Armen and others",
    collaboration = "CMS",
    title = "{Two-particle azimuthal correlations in {\ensuremath{\gamma}}p interactions using pPb collisions at sNN=8.16TeV}",
    eprint = "2204.13486",
    archivePrefix = "arXiv",
    primaryClass = "nucl-ex",
    reportNumber = "CMS-HIN-18-008, CERN-EP-2021-100",
    doi = "10.1016/j.physletb.2023.137905",
    journal = "Phys. Lett. B",
    volume = "844",
    pages = "137905",
    year = "2023"
}

@article{ATLAS:2026sct,
    author = "Aad, Georges and others",
    collaboration = "ATLAS",
    title = "{Observation of impact parameter dependent modifications of nuclear parton distributions in photonuclear Pb+Pb collisions at $\sqrt{s_\mathrm{NN}} = 5.02$ TeV with the ATLAS detector}",
    eprint = "2604.20559",
    archivePrefix = "arXiv",
    primaryClass = "nucl-ex",
    reportNumber = "CERN-EP-2026-095",
    month = "4",
    year = "2026"
}

@article{ATLAS:2026cxr,
    author = "Aad, Georges and others",
    collaboration = "ATLAS",
    title = "{Measurement of jet photoproduction in ultra-peripheral Pb+Pb collisions without nuclear breakup at $\sqrt{s_\mathrm{NN}} = 5.02$ TeV with the ATLAS detector}",
    eprint = "2604.24435",
    archivePrefix = "arXiv",
    primaryClass = "nucl-ex",
    reportNumber = "CERN-EP-2026-125",
    month = "4",
    year = "2026"
}

@article{Strikman:2005yv,
    author = "Strikman, Mark and Vogt, Ramona and White, Sebastian N.",
    title = "{Probing small x parton densities in ultraperipheral AA and pA collisions at the LHC}",
    eprint = "hep-ph/0508296",
    archivePrefix = "arXiv",
    doi = "10.1103/PhysRevLett.96.082001",
    journal = "Phys. Rev. Lett.",
    volume = "96",
    pages = "082001",
    year = "2006"
}

@article{Klein:2002wm,
    author = "Klein, Spencer R. and Nystrand, Joakim and Vogt, Ramona",
    title = "{Heavy quark photoproduction in ultraperipheral heavy ion collisions}",
    eprint = "hep-ph/0206220",
    archivePrefix = "arXiv",
    doi = "10.1103/PhysRevC.66.044906",
    journal = "Phys. Rev. C",
    volume = "66",
    pages = "044906",
    year = "2002"
}

@article{Adeluyi:2012ds,
    author = "Adeluyi, Adeola and Bertulani, C. A. and Murray, M. J.",
    title = "{Nuclear effects in photoproduction of heavy quarks and vector mesons in ultraperipheral PbPb and pPb collisions at the LHC}",
    eprint = "1208.6258",
    archivePrefix = "arXiv",
    primaryClass = "nucl-th",
    doi = "10.1103/PhysRevC.86.047901",
    journal = "Phys. Rev. C",
    volume = "86",
    pages = "047901",
    year = "2012"
}

@article{Helenius:2018bai,
    author = "Helenius, Ilkka",
    title = "{Simulations of photo-nuclear dijets with Pythia 8 and their sensitivity to nuclear PDFs}",
    eprint = "1806.07326",
    archivePrefix = "arXiv",
    primaryClass = "hep-ph",
    doi = "10.22323/1.316.0113",
    journal = "PoS",
    volume = "DIS2018",
    pages = "113",
    year = "2018"
}

@article{Gimeno-Estivill:2025rbw,
    author = {Gimeno-Estivill, Patricia and Lappi, Tuomas and M{\"a}ntysaari, Heikki},
    title = "{Inclusive D0 photoproduction in ultraperipheral collisions}",
    eprint = "2503.16108",
    archivePrefix = "arXiv",
    primaryClass = "hep-ph",
    doi = "10.1103/7741-585p",
    journal = "Phys. Rev. D",
    volume = "111",
    number = "11",
    pages = "114036",
    year = "2025"
}

@article{Goncalves:2025wwt,
    author = {Gon{\c{c}}alves, Victor P. and Santana, Luana and Sch{\"a}fer, Wolfgang},
    title = "{Investigating the inclusive D0 photoproduction in ultraperipheral PbPb collisions at the Large Hadron Collider}",
    eprint = "2506.02223",
    archivePrefix = "arXiv",
    primaryClass = "hep-ph",
    doi = "10.1016/j.physletb.2025.139859",
    journal = "Phys. Lett. B",
    volume = "869",
    pages = "139859",
    year = "2025"
}

@article{Guzey:2018dlm,
    author = "Guzey, V. and Klasen, M.",
    title = "{Inclusive dijet photoproduction in ultraperipheral heavy ion collisions at the CERN Large Hadron Collider in next-to-leading order QCD}",
    eprint = "1811.10236",
    archivePrefix = "arXiv",
    primaryClass = "hep-ph",
    reportNumber = "MS-TP-18-30",
    doi = "10.1103/PhysRevC.99.065202",
    journal = "Phys. Rev. C",
    volume = "99",
    number = "6",
    pages = "065202",
    year = "2019"
}

@article{Guzey:2019kik,
    author = "Guzey, V. and Klasen, M.",
    title = "{Constraints on nuclear parton distributions from dijet photoproduction at the LHC}",
    eprint = "1902.05126",
    archivePrefix = "arXiv",
    primaryClass = "hep-ph",
    reportNumber = "MS-TP-19-03",
    doi = "10.1140/epjc/s10052-019-6905-2",
    journal = "Eur. Phys. J. C",
    volume = "79",
    number = "5",
    pages = "396",
    year = "2019"
}

@article{Guzey:2020ehb,
    author = "Guzey, Vadim and Klasen, Michael",
    title = "{How large is the diffractive contribution to inclusive dijet photoproduction in ultraperipheral collisions at the LHC?}",
    eprint = "2012.13277",
    archivePrefix = "arXiv",
    primaryClass = "hep-ph",
    reportNumber = "MS-TP-20-46",
    doi = "10.1103/PhysRevD.104.114013",
    journal = "Phys. Rev. D",
    volume = "104",
    number = "11",
    pages = "114013",
    year = "2021"
}

@article{Eskola:2024fhf,
    author = "Eskola, Kari J. and Guzey, Vadim and Helenius, Ilkka and Paakkinen, Petja and Paukkunen, Hannu",
    title = "{Spatial resolution of dijet photoproduction in near-encounter ultraperipheral nuclear collisions}",
    eprint = "2404.09731",
    archivePrefix = "arXiv",
    primaryClass = "hep-ph",
    doi = "10.1103/PhysRevC.110.054906",
    journal = "Phys. Rev. C",
    volume = "110",
    number = "5",
    pages = "054906",
    year = "2024"
}

@article{Shao:2025bma,
    author = "Shao, Hua-Sheng and Simon, Lukas",
    title = "{Automated next-to-leading order QCD and electroweak predictions of photon-photon processes in ultraperipheral collisions}",
    eprint = "2504.10104",
    archivePrefix = "arXiv",
    primaryClass = "hep-ph",
    doi = "10.1007/JHEP07(2025)020",
    journal = "JHEP",
    volume = "07",
    pages = "020",
    year = "2025"
}

@article{Zhang:2022tee,
    author = "Zhang, Cheng and Dai, Qian-Shun and Shao, Ding Yu",
    title = "{Azimuthal decorrelation for photon induced dijet production in ultra-peripheral collisions of heavy ions}",
    eprint = "2211.07071",
    archivePrefix = "arXiv",
    primaryClass = "hep-ph",
    doi = "10.1007/JHEP02(2023)002",
    journal = "JHEP",
    volume = "2023",
    number = "02",
    pages = "002",
    year = "2023"
}

@article{Hoeche:2023gme,
    author = "H{\"o}che, Stefan and Krauss, Frank and Meinzinger, Peter",
    title = "{Resolved photons in Sherpa}",
    eprint = "2310.18674",
    archivePrefix = "arXiv",
    primaryClass = "hep-ph",
    reportNumber = "FERMILAB-PUB-23-623-T, IPPP/23/59",
    doi = "10.1140/epjc/s10052-024-12551-w",
    journal = "Eur. Phys. J. C",
    volume = "84",
    number = "2",
    pages = "178",
    year = "2024"
}

@article{Meinzinger:2023xuf,
    author = "Meinzinger, Peter and Krauss, Frank",
    title = "{Hadron-level NLO predictions for QCD observables in photo-production at the Electron-Ion Collider}",
    eprint = "2311.14571",
    archivePrefix = "arXiv",
    primaryClass = "hep-ph",
    reportNumber = "IPPP/23/70",
    doi = "10.1103/PhysRevD.109.034037",
    journal = "Phys. Rev. D",
    volume = "109",
    number = "3",
    pages = "034037",
    year = "2024"
}

@article{Hatta:2020bgy,
    author = "Hatta, Yoshitaka and Xiao, Bo-Wen and Yuan, Feng and Zhou, Jian",
    title = "{Anisotropy in Dijet Production in Exclusive and Inclusive Processes}",
    eprint = "2010.10774",
    archivePrefix = "arXiv",
    primaryClass = "hep-ph",
    doi = "10.1103/PhysRevLett.126.142001",
    journal = "Phys. Rev. Lett.",
    volume = "126",
    number = "14",
    pages = "142001",
    year = "2021"
}

@article{Hatta:2021jcd,
    author = "Hatta, Yoshitaka and Xiao, Bo-Wen and Yuan, Feng and Zhou, Jian",
    title = "{Azimuthal angular asymmetry of soft gluon radiation in jet production}",
    eprint = "2106.05307",
    archivePrefix = "arXiv",
    primaryClass = "hep-ph",
    doi = "10.1103/PhysRevD.104.054037",
    journal = "Phys. Rev. D",
    volume = "104",
    number = "5",
    pages = "054037",
    year = "2021"
}

@article{Jung:1993gf,
    author = "Jung, Hannes",
    title = "{Hard diffractive scattering in high-energy e p collisions and the Monte Carlo generator RAPGAP}",
    reportNumber = "DESY-93-182",
    doi = "10.1016/0010-4655(94)00150-Z",
    journal = "Comput. Phys. Commun.",
    volume = "86",
    pages = "147--161",
    year = "1995"
}

@article{Hatta:2016dxp,
    author = "Hatta, Yoshitaka and Xiao, Bo-Wen and Yuan, Feng",
    title = "{Probing the Small- x Gluon Tomography in Correlated Hard Diffractive Dijet Production in Deep Inelastic Scattering}",
    eprint = "1601.01585",
    archivePrefix = "arXiv",
    primaryClass = "hep-ph",
    reportNumber = "YITP-16-1",
    doi = "10.1103/PhysRevLett.116.202301",
    journal = "Phys. Rev. Lett.",
    volume = "116",
    number = "20",
    pages = "202301",
    year = "2016"
}

@article{Collins:1997sr,
    author = "Collins, John C.",
    title = "{Proof of factorization for diffractive hard scattering}",
    eprint = "hep-ph/9709499",
    archivePrefix = "arXiv",
    reportNumber = "PSU-TH-189",
    doi = "10.1103/PhysRevD.57.3051",
    journal = "Phys. Rev. D",
    volume = "57",
    pages = "3051--3056",
    year = "1998",
    note = "[Erratum: Phys.Rev.D 61, 019902 (2000)]"
}

@article{CDF:2000rua,
    author = "Affolder, T. and others",
    collaboration = "CDF",
    title = "{Diffractive Dijets with a Leading Antiproton in $\bar{p}p$ Collisions at $\sqrt{s} = 1800$ GeV}",
    reportNumber = "FERMILAB-PUB-00-055-E, CDF-5203",
    doi = "10.1103/PhysRevLett.84.5043",
    journal = "Phys. Rev. Lett.",
    volume = "84",
    pages = "5043--5048",
    year = "2000"
}

@misc{hepdata.156979.v1,
    author = "{ATLAS Collaboration}",
    title = "{Measurement of photonuclear jet production in ultra-peripheral Pb+Pb collisions at $\sqrt{s_\mathrm{NN}} = 5.02$ TeV with the ATLAS detector}",
    howpublished = "HEPData record, \href{https://doi.org/10.17182/hepdata.156979.v1}{doi:10.17182/hepdata.156979.v1}",
    year = "2025"
}

\end{document}